\RequirePackage{fix-cm}
\documentclass[natbib, smallextended]{svjour3}       
\smartqed  
\usepackage{graphicx}
\usepackage{url}
\usepackage{hyphenat}
\usepackage[table,xcdraw]{xcolor}
\newcolumntype{L}[1]{>{\raggedright\let\newline\\\arraybackslash\hspace{0pt}}m{#1}}
\journalname{Information Retrieval Journal}
\begin{document}

\title{An artist ranking system based on social media mining}


\author{Amalia F. Foka}


\institute{A. F. Foka \at
              Department of Fine Arts \& of the Sciences of Art, University of Ioannina, 45110, Ioannina, Greece \\
              Tel.: +30-26510-05915\\
              Fax: +30-26510-07065\\
              \email{afoka@cc.uoi.gr}           
}

\date{Received: date / Accepted: date}

\maketitle
\begin{center}\footnotesize\emph{This preprint has not undergone peer review or any post-submission improvements or corrections. The Version of Record of this article is published in Information Retrieval Journal, 21(5), 410--448 (2018), and is available online at \url{https://doi.org/10.1007/s10791-018-9328-z}.}\end{center}

\begin{abstract}
Currently users on social media post their opinion and feelings about almost everything. This online behavior has led to numerous applications where social media data are used to measure public opinion in a similar way as a poll or a survey. In this paper, we will present an application of social media mining for the art market. To the best of our knowledge, this will be the first attempt to mine social media to extract quantitative and qualitative data for the art market. Although there are previous works on analyzing and predicting other markets, these methodologies cannot be applied directly to the art market. In our proposed methodology, artists will be treated as brands. That is, we will mine Twitter posts that mention specific artists' names and attempt to rank artists in a similar manner as brand equity and awareness would be measured. The particularities of the art market are considered mainly in the construction of a topic-specific user network where user expertise and influence is evaluated and later used to rank artists. The proposed ranking system is evaluated against two other available systems to identify the advantages it can offer.
\end{abstract}

\section{Introduction}
\label{introduction}
Social media users are currently estimated to approximately 2 billion \citep{statista-social-users}. The content of the posts these users make has been used extensively in applications to quantify the digital reputation economy. Users on social media post their personal opinion and feelings about almost everything. On the other hand, almost every business firm from any market sector is also present on the social media mainly for the purposes of marketing and communicating with their customer base.

This online behaviour has led to numerous applications where social media data are used to measure public opinion in a similar way as a poll or a survey. Applications range from prediction of an election winner or product sales \citep{Jin:2010:WSM:1873951.1874196}, market analysis and industry competition \citep{He2013464}, prediction of the stock market \citep{Bollen20111}, identification of adverse drug reactions \citep{Yang:2012:SMM:2389707.2389714}, measurement of brand awareness \citep{peetz2015} and brand equity \citep{doi:10.1287/mksc.2015.0968}, to name but a few.

In this paper, we will present an application of social media mining for the art market. To the best of our knowledge, this will be the first attempt to mine social media to extract quantitative and qualitative data for the art market. Although there are previous works on analyzing and predicting other markets, these methodologies cannot be applied directly to the art market. As it is stated in \citep{poor-artists}, the economy of the arts is extraordinary. The foremost difficulty with the art market is the available data. The sales data from the secondary market (i.e. auctions), which some firms collect, are not freely available. However, when we consider the primary market (i.e. sales from galleries, dealers, etc.) there is no data available at all. Another difficulty is that even if there were available price data, we could not make estimates based only on the market value of artworks. Artworks as products incorporate cultural values that are hard to quantify and estimate. Finally, the art world is elitist and certain social groups with higher cultural status or buying power have a greater role in structuring the cultural value and in effect the market value of an artwork. Consequently, mining the general public opinion cannot be exploited to make estimates for the art market.

In our proposed methodology, we will treat artists as brands. That is, we will mine Twitter posts that mention specific artists' names and we will attempt to rank artists based on the inherent cultural value of their works. To achieve this we will work in a similar manner as if we were interested in measuring a brand's awareness and equity but taking into account the particularities of the art market. We will first show how we can build a network of users that are influential. These users will be assessed on their expertise and the extent in which they participate in the social construction of cultural value. User evaluation will then be utilized to weigh the importance of mined tweets to estimate each artist's ranking. Obtained ranking results will be evaluated as trends rather than per se facts for their accuracy since there are no data to compare them with. Estimated trends will be correlated with other available artist rankings to demonstrate the advantages of our methodology.

The remainder of this paper is organized as follows. Section 2 is a brief review of how the art market is organized and establishes the necessity of the proposed application. Section 3 presents a literature review of social media data mining applications for other economies. Sections 4 and 5 detail our methodological approach as well as some key findings. Section 6 presents the final artist ranking results and discusses them in depth. Section 7 concludes with suggestions for future research.

\section{The art market}
\label{artmarket}
The economy of the arts might be considered exceptional for some scholars \citep{poor-artists} but for those who are not inside the art world \citep{danto-artworld} it might seem as a peculiar economy.

The art world in \citep{art-worlds-becker} is regarded as a network of people: suppliers of materials, distributors of artworks, fellow artists, critics, theorists, and audiences. Works of art are produced within this network of people. In \citep{seven-days-art-world} the art world is seen as a \emph{"loose network of overlapping subcultures held together by a belief in art"}. The most prominent actors behind the art scenes encompass roles as artists, dealers, curators, critics, collectors, and auction-house experts. In general, although at different periods of time the notion of who constitutes the art world might vary what remains as a constant is that not everybody can participate in the art world. The latter is mostly comprised of certain social groups, elites, either due to their higher cultural status or their higher purchasing power.

The elitist nature of the art world and/or the cultural superiority of actors in it, is actually what makes the economy of arts exceptional mainly in the sense of how prices are formed. In most economies prices are determined based on the supply and demand. Not surprisingly, this is not the case in the art economy. Certainly, there are also other economies in which prices are not determined based on the supply and demand. For example, in the economy of haute couture the price of a clothing item incorporates a must have value mainly due to the high symbolic value directly relevant to the commercial success and fame of the designer. Haute couture is accessible only to a certain elite group due to its purchasing power. The main distinctive factor of the art economy, when compared to the haute couture economy or other luxury product economies, is that an artwork as a product conveys for its owner cultural values as well as other values. These conveyed cultural values make artworks virtually priceless and can lead to astronomical prices.

The study of the economy of the arts started gaining interest during the 90's when prices reached excessive levels. A significant number of studies have been published since then \citep{pricing-priceless,Talking-Prices,12-million,seven-days-art-world,graw-highprice,boll-forsale,degen-market}, which attempt to explore the main factors that contribute to the formation of artwork prices and are summarized below :

\begin{description}
  \item[\textbf{aesthetic value}] the value of an artwork when appreciated or experienced
  \item[\textbf{social value}] the gained social status by the ownership of an artwork
  \item[\textbf{investment value}] the safety gained from investing in an artwork since prices never drop.
\end{description}

Wealthy people try to find ways to invest their money and art could be a great investment since the usual practice for living artists is that prices never drop. The statement that prices in the art world never drop might initially sound unreasonable or even illegal, as it would be in most other economies. However, in the art world there are two kinds of markets:
\begin{description}
  \item[\textbf{the primary market}] where artworks are sold for the first time either directly by the  artists or by their representatives (e.g. a gallery) and
  \item[\textbf{the secondary market}] where artworks are resold by auction houses.
\end{description}

In the primary market, gallery owners have total control over the price of an artwork. The prices are set according to the gallery's as well the artist's prestige, status and fame. Even in the case where the gallery owner overprices some works of art and they don't sell, prices will not drop. And this is because if prices did drop this would have a negative effect in the art world's perception about the credibility and quality of the gallery as well as the artist. As explained in \citep{poor-artists}, it is the persistent beliefs about art and artists that ultimately govern the art economy. In later sections of this paper, the use of social media mining will be justified as a means for mapping such persistent beliefs about art.

In the case of the secondary market, auction-house experts research previous auction data and retail gallery sales to determine a minimum presale estimate price, a reserve price and the opening bid amount. These data determine whether a certain artwork will be finally auctioned. If it is not almost certain that the artwork will be sold at a desired price it will not be auctioned. In almost all cases, artwork prices raise excessively after they enter the secondary market. In conclusion, the event of an artwork's price to drop is highly unlikely or even impossible in the way the art economy is structured.

Another significant factor that determines art prices is art's integrated social value. Art has a high symbolic content that is used by art buyers to mark their social status. It is not surprising that works of art can be found primarily among wealthy people and institutions. In a way, this is one of the causes for the recent phenomenon of star artists. The social status gained by the acquisition of an artwork is directly proportional to how recognizable the artist's name is, not necessarily by the general public but at least by the elite of the art world. For this reason, we will later propose to treat artist's names as brands while mining social data with the intent to estimate social values.

The discussion in the art world about how the aesthetic value of an artwork is determined is long and beyond the scope of this paper. In general, today it is concluded that the aesthetic value and market value are interdependent. In \citep{Talking-Prices}, it is maintained that in general higher prices signal to consumers a higher quality (i.e. aesthetic value), as it is often the case in other economies as well. Furthermore, today it is accepted that experts with high cultural power are the ones who establish the aesthetic value. Moreover, in \citep{poor-artists} it is stated that aesthetic value is in practice a social construction that occurs between experts and is related to reputations. Again, we will later show how social data can be utilized to identify the social construction of the aesthetic value based on the notion of reputations.

To conclude our discussion about the art market, we have identified its basic traits and some of the key factors that determine art prices. It is evident, that the actors in the art world would have the necessity to have access to art economy data either for pure research purposes or to decide what to buy. Following, we will present the major available art market information services and later it will be discussed what additional information our proposed methodology can provide.

\subsection{Art Market Information Services}
\label{art-market-info-services}
The global sales of art in 2015 were estimated to \$63.8 billion \citep{tefaf2016}. Auction sales were estimated to the 47\% of the total global art sales and the rest 53\% to private sales (galleries, dealers, etc.). Furthermore, the total revenue of global sales of art was generated by 38.1 million transactions. The size of the art market dictates involved actors to entail services that provide data and analysis before making a decision for a transaction. Following, we will describe some of the most popular art market information services.

Artprice \citep{artprice} gives access to its subscribers to auction sales data since 1962. They also provide the Artprice indicator\texttrademark\ that estimates the potential current value of an artwork given the amount spent to purchase it at some time in the past. The Art Price Global Index measures the total worldwide turnover of auction sales. Finally, Artprice releases an annual report for the art market, available also to non-subscribers, where statistics for global auction sales are presented as well as a ranking with the top 500 artists by auction revenue.

The European Fine Art Foundation (TEFAF) also publishes an annual report with statistics about the global art market. The TEFAF report does not focus only on auction sales as it is the case with the Artprice annual report. It includes data from auctioneers, dealers, collectors, industry observers and art sales databases. Consequently, it includes data from the primary market as well. However, we should note that sales data for the primary market are collected with polls to worldwide dealers. There is no available database for the primary art market sales and although respondents to the poll represent only a fraction of the worldwide dealers, the obtained results provide useful insights.

The artnet \citep{artnet} is another subscription based service which includes a price database of auction results since 1985. Additionally, they offer an Analytics Reports service where users can create customized reports to get insights on artists' auction sales performance and artwork price rankings.

Other similar services that provide price databases for auction results are the Blouin Art Sales Index \citep{blouin}, the ArtNexus \citep{artnexus} and the FindArtInfo \citep{FindArtInfo}.

What is obvious from the above list of art market information services is that almost all of them are dedicated to auctions. However, as it has already been mentioned, the secondary market represents approximately only half of the total art market. It is obvious that there is a lack of price data for the primary market. This is expected due to its loose structure and it would be impossible to envisage a price database for sales in galleries, art fairs, etc.

Following, we will discuss in more detail Artfacts.Net, an online service that attempts to tackle the problem of the lack of price data in the primary market with the utilization of the economy of attention. That is, they measure exhibition success instead of sales success.

\subsubsection{Artfacts.Net}
\label{artfacts}

Artfacts.Net \citep{artfacts} is an online subscription service that started in 2001 and offers a database, where someone can find information on exhibitions, artists, works of art, etc. as well as an artist ranking system.

What differentiates Artfacts.Net from the previously mentioned services is that it is not focused on auctions only. The artist ranking system evaluates artists based on their exhibition success, namely on the economy of attention. The museum's or gallery's fame and success is in a way transferred to the artist.

Artfacts.Net has in its database 550,406 artist biographies and 33,954 art institutions worldwide. At this time, it has listed 2,737 current or upcoming exhibitions worldwide. The database is updated manually and practically it cannot include everything in the art world globally. This is why users have the option to report missing information on artists, exhibitions, galleries and museums. At present, the Artfacts.Net web page states that the last database update was over three months ago.

Artfacts.Net ranks almost 100,000 artists \citep{artfacts-top100} according to a point system. For example, Frank Stella holds the 109th position with 11,530.82 points. Unfortunately, detailed information on how points are a\-warded is not given. The only information available is that points indicate the amount of attention each artist has received from art institutions.

Marek Claassen, the director of Artfacts.net, illustrates that awarded points attempt to quantify how much embedded an artist is in the international art world \citep{artfacts-interview}. The number of countries, collections and galleries an artist's work is exhibited is counted, along with the number of solo and group shows. Artists are awarded points equal to the exhibition value of the gallery or museum that hosted them. The exhibition value raises according to the number of international artist exhibitions the gallery or museum has hosted.

The Analysis page for Frank Stella \citep{artfacts-stella}, that is accessible as a trial to the subscription service, reveals more information on awarded points. He received 1,360.77 points for 25 exhibitions in 2016. Again, there are no details on the points for each exhibition but only the average, minimal, medial and maximal points of exhibitions. Subscribers can only get insight on whether an artist tends over the years to participate in more exhibitions or not and whether the average exhibition value increases or decreases.  Furthermore, no details can be found for the remaining points up to the total 11,530.82 Frank Stella received in 2016.

Analysis pages also provide statistics and graphs that illustrate an artist's exhibition history by: (i) the different types of art institutions (e.g. festivals, galleries, museums, etc.), (ii) the type of exhibitions (i.e. solo or group), (iii) ranking over years and finally (iv) a peer group analysis. The peer group represents artists who usually exhibit collectively in group shows. Its analysis correlates the ranking evolution for artists in the same group.

In conclusion, Artfacts.Net might have some limitations but currently it is the only service that provides an artist ranking based on data different than auction sales. Subsequently, it is the only service that ultimately ranks artists in the primary market.
\section{Mining social media for market data}
The review of the available art information services makes it apparent that just like for any other market, the actors in the art world require information, data analysis and statistics. Art buyers behave just like any other buyer; they are looking to maximize their gains. The main distinction is that art buyers not only wish to maximise monetary gain but also non-monetary gain from the aesthetic and social values inherent in artworks, that is the cultural value as explained in Section \ref{artmarket}.

A recent research topic is mining social media data to forecast stock market behavior. Most such approaches mine data for specific firm stocks or indexes and employ sentiment analysis or clustering techniques to forecast the daily stock market behavior or stock return, risk and stock comovement \citep{Bollen20111, Oliveira2013,Liu20153893,Smailovic2013,Arias:2014:FTD:2542182.2542190}. The notion behind these approaches is that the general public mood is correlated with stock market behavior.

All the above mentioned approaches for estimation and forecasting cannot be directly applied to the art market since there are no publicly available price data. Furthermore, as it has already been stated in Section \ref{artmarket}, an artwork as a product possesses cultural values, that affect its price, mostly inherent with the artist's recognition and appreciation by the art world. Thus, it is proposed to mine social media data to estimate the inherent cultural values of an artist's name. The closest analogous to this is measuring brand equity, awareness and perceptions. Hence, the suggestion to treat artists as brands for this study.

A brand's equity value infers intangible aspects like perceived quality, customer loyalty and satisfaction. Recently, more than a few methodologies have been presented that measure a brand's equity value with the utilization of social media data mining. Following, the equity value is often used to estimate a firm's stock market behavior \citep{Yu2013919}.
\cite{chung2015} mine Twitter data to determine the adjectives used to describe a brand and its products. \cite{Tucker15quantifyingproduct, He2013464} collect product reviews from Twitter and utilize sentiment analysis to classify them as positive or negative to ascertain equity value. Other approaches obtain product reviews from other social media to predict stock market performance based on equity value \citep{Luo2013}. Similar approaches have also been used for measuring a city's brand equity value \citep{Andehn2014}.

Overall, the foundation of all the above mentioned methodologies is that they attempt to extract the wider possible public opinion for a brand and its products. Their main differences lie in the particular approaches used to collect data, clean data, estimate sentiment and finally in which ways the public opinion will be exploited for price or other estimates.

Yet again, the approaches for brand equity estimation cannot be directly applied to the art market since only the opinion of certain elite groups are important in the social construction of cultural value.

A quite different approach is presented by \cite{doi:10.1287/mksc.2015.0968} to mine brand perceptions from Twitter. The authors wish to correlate brands with specific attributes (e.g. eco-friendliness). Instead of mining tweets about the specified attribute, a user network is built that is relevant to the attribute. Then, the brand's correlation to the attribute is determined as the correlation of its follower's with the user network. Topic specific user networks will be exploited in our proposed methodology as it will be later detailed in Section \ref{user-network}.

Subsequent sections of this paper will detail the proposed social media data mining methodology that takes into consideration the particularities of the art market.

\section{Data Collection \& Cleaning}

\subsection{Data Collection}
Currently there are numerous social media sites, each one of them with a different set of characteristics and features for their users. For our study, we will mine data from Twitter. Twitter is a microblogging service with over 300 million users \citep{statista-social-users}, who post short messages, up to 140 characters. Twitter posts are appropriate for our research due to the large number of publicly available messages and their predominantly textual nature.

Twitter offers developers access to data through three different APIs. The Twitter Search API \citep{twitter-search-api} allows to retrieve tweets posted during the last 7 days using search criteria (e.g. keywords, usernames, etc.). Approximately 500 million tweets are generated each day and Twitter imposes certain limitations on the amount of data that can be retrieved \citep{twitter-rate-limits} for the safety of their infrastructure but also because Twitter does not want to offer publicly all user data. A developer is limited to making 180 search requests in a 15 minute period. Each search query for a specific keyword returns approximately the most recent 5,000 tweets.

The Twitter Sample Streaming API \citep{twitter-streaming-api} provides tweets as they happen in near real-time. Again, API users can specify the keywords they wish to track. Hence, the streaming API will return in real-time tweets that are relative to the specified keywords. However, the main drawback is that it only provides a small random sample of the total tweets; in most cases 1\%-2\% of the total tweets generated. This percentage is dependent on the actual popularity of the tracked keywords.

Finally, the third way to access Twitter data is by the Twitter Firehose \citep{twitter-firehose}. The Twitter Firehose is very similar to the Twitter Sample Streaming API only that it guarantees that it will return in near real-time the 100\% of generated tweets that match the specified criteria. However, the Twitter Firehose is not free as it is available only through Twitter's enterprise API platform GNIP\footnote{https://gnip.com/}.

\begin{figure*}[!ht]
  \centering
  \includegraphics[width=0.95\textwidth]{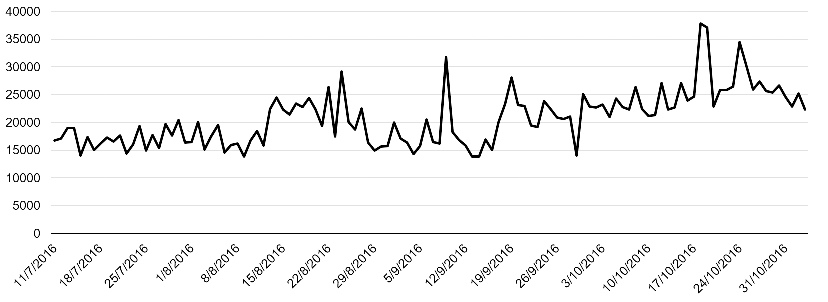}
  \caption{The total number of tweets retrieved daily for all 548 artist names from July 11th 2016 to November 11th 2016.}
  \label{fig:data-collected}
\end{figure*}

In our implementation data were collected daily from July 11th 2016 to November 11th 2016 through the Twitter Search API with the utilization of the Tweepy library for Python \citep{tweepy}. The total number of tweets retrieved daily is shown in Figure \ref{fig:data-collected}. Data were collected for the 548 unique artists included in the Top 500 artists by auction revenue in 2015 \citep{rama2016} and the Artfacts.Net Top 100 \citep{artfacts-top100}. Artists from both lists were included since the first one refers only to auction performance while the latter to exhibition performance. This will allow us to evaluate the results of our approach against both rankings as well as with regard to the primary and secondary market.

Every day Twitter was searched for posts that included the name of each one of the 548 artists considered in our study. To overcome some of the limits imposed by the Twitter Search API, a pagination technique was utilized \citep{twitter-pagination}. Due to the nature of the Twitter Search API there were fetched retweets for which the original tweet was not retrieved. A procedure was implemented where the missing original messages were requested. In this manner, the total number of retrieved messages were further increased by approximately 10\%.

In total, over 2.6 million tweets were retrieved from approximately 1 million unique users. It should be noted that the search was limited in tweets written in English. Nonetheless, this does not affect the global nature of our search since users most often write posts in English, even if they are located in a non-English speaking country, when they want to comment something that overreaches the interest of the local public. The 2.6 million retrieved tweets are associated with 150 unique countries. The country field in a Tweet object \citep{twitter-tweets} as retrieved from the Twitter API is not always present. Nevertheless, we still can get an indication about the validity of our statement that even though we search only for tweets written in English our search reflects the global mentions of an artist's name.

\subsection{Data Cleaning}
\label{data-cleaning}
One of the main difficulties when mining tweets for specific keywords is to verify which tweets are actually relevant. This problem arises due to word polysemy but also particularly in our study due to synonymy.

Since we search for tweets that mention an artist's name the problem of synonymy becomes central. A representative example is with the search for the artist Claudio Bravo which also returned a significant number of tweets about the famous football player Claudio Bravo. Cases like this one inflict a serious integrity problem to the collected data.

Typically in such cases topic modelling techniques are utilized for polysemy disambiguation. In essence, topic modelling techniques analyze plain-text documents for semantic structure. This is achieved by representing a corpus of documents as sparse vectors on which statistical techniques are applied to find word co-occurrence patterns that represent a topic. Popular algorithms for topic inference include the Latent Semantic Analysis (LSA) \citep{Hofmann:1999:PLS:312624.312649} and  the Latent Dirichlet Allocation (LDA) \citep{blei2003latent}.

Although the above mentioned topic modelling techniques have been applied successfully to numerous applications, the same does not hold when applied to short tweets. Since these techniques rely on word frequencies, it is anticipated that it will be hard to infer which words will be more correlated in each short text \citep{Hong:2010:EST:1964858.1964870}. Furthermore, it is also hard to deduce the context of a short message for polysemy or synonymy disambiguation.

Quite a few approaches are present in the literature that attempt to alleviate the identified problems with topic modelling in short messages \citep{Weng:2010:TFT:1718487.1718520, 6778764,Zhao:2011:CTT:1996889.1996934}. In our implementation we employed the approach presented by \cite{Weng:2010:TFT:1718487.1718520} where tweets posted by each individual user are aggregated into a single document. This methodology overcomes the deficiencies of short texts as noted previously and is one of the most popular currently in the literature. Although the authors applied tweet aggregation to identify the topics a user is interested into, we will apply it to identify the topic of a tweet.

After tweets were aggregated into documents for each unique user, topic modelling was performed with the LDA implementation of the Gensim library for Python \citep{Rehurek10softwareframework}. The latest dump of all English Wikipedia articles \citep{wikipedia} was utilized as a training corpus. Then, similarity queries for each document against the identified Wikipedia topics were performed.

As it was expected this methodology worked well in cases a user had made enough posts. For example, the user Man City News (@mcnewsmcfc), from whom 277 tweets were retrieved, was correctly identified with a football related topic. Hence, all 277 tweets by this user can be disregarded since it is now certain that they do not mention Claudio Bravo the artist. The same holds for the user Janna (@JannaDbunny) whose 286 tweets were retrieved when querying about the artist Christo. LDA correctly identified this user to a topic related to video games since her posts were talking about Christo the character from the video game Disgaea 5: Alliance of Vengeance.

The setback with the tweet aggregation methodology is that it cannot work well for all retrieved tweets. This is due to the fact that almost 70\% of the unique users, whose tweets were retrieved, have posted only a single tweet. As a result, the aggregation methodology would not improve LDA results for topic identification. The aforementioned percentage of users with only a single tweet is significantly higher than the stated 15\% in the study of \cite{Weng:2010:TFT:1718487.1718520}.

Intuitively, this could be explained as the result of the common habit to mention very well-known artist names to comment on circumstances unrelated to the art world. For example, when querying about Vincent van Gogh a tweet was fetched with the text \emph{``bruh i swear i just seen vincent van gogh on the train''} \citep{jeremylafty} by a user who has posted only this single tweet. Moreover, 11,229 retweets of this post were also retrieved. This number of retweets could affect significantly our later evaluation of how often van Gogh is mentioned if they are not correctly identified as not relevant.

Thus, we will next present a new methodology for evaluating a tweet's topic relevance based on the originating user's position in a topic-specific network of users.

\section{Topic-specific network of users for topic modelling and user influence estimation}
\label{user-network}
As we have already described in Section \ref{artmarket}, the art market is elitist. Therefore, not all opinions are equally significant in deciding what is important or of high value in the art world. This perception has to be accounted in the construction of the topic-specific network of users.

In the retrieved tweets, there are many occasions where the name of a very well-known artist is used to describe something that is not necessarily pertinent to the purpose of our study. For example, quite a few twitterers comment on plastic surgeons by using Picasso as a reference. One such tweet is: \emph{``Never go to a plastic surgeon with pictures of Picasso on his office wall.''} \citep{picasso-surgeon}. This type of tweets undoubtedly do not infer valuable insight on the inherent cultural value of an artist's name. The only information we can extract from tweets like these is that certain artists are well-known to the general public. The difficulty in estimating an artist's cultural value is further deepened by the frequent tweets with well-known artists' quotes or titles of widely recognized artworks. In most cases tweets like these is a mean of expressing a user's personal feelings.

As we have already stated, in this study we propose to treat artists as brands; for which similar methodologies to ours have been used to measure brand awareness or brand equity. Although, the previously mentioned type of tweets would still be valuable in the case of brands, as wide recognition is typically desired, in the elitist art world wide recognition is not necessarily commended.

Consequently, the topic-specific network of Twitter users will be structured in an elitist manner to reflect the art world. Our methodology for the construction of the elitist topic-specific network was stimulated by the notion of \emph{exemplar} Twitter users used by \cite{doi:10.1287/mksc.2015.0968}. The authors attempted to find individuals or organizations that are strongly affiliated with a specific attribute (e.g. eco-friendliness) so that they later can assess the perceived relationship between a brand and this attribute.

\subsection{Construction of a topic-specific network of users}
\label{construction-user-network}
The elitist topic-specific network of users is built with the following steps summarized below:
\begin{enumerate}
  \item \textbf{Input}
  \begin{itemize}
    \item $E$: the manually defined set of exemplar Twitter accounts
  \end{itemize}
  \item \textbf{Collect Friends \& Followers}
  \begin{itemize}
    \item $F_E$: Collect the set of Twitter accounts, $F_E$, that are friends with each exemplar in $E$.
    \item $O_E$: Collect the set of Twitter accounts, $O_E$, that follow each exemplar in $E$.
  \end{itemize}
  \item \textbf{User Topic Expertise \& Influence Evaluation}
   \begin{itemize}
    \item Evaluate the topic expertise, $T_u$, for each user $u \in E \cup F_E \cup O_E$.
    \item Evaluate the topic influence, $I_u$ for each user $u \in E \cup F_E \cup O_E$.
  \end{itemize}
\end{enumerate}

\subsection{Selection of the Exemplar Twitter Accounts}
\label{exemplar-select}
\cite{doi:10.1287/mksc.2015.0968} utilized an automated methodology for determining the exemplar Twitter accounts. Users included in more than two Twitter Lists \footnote{Any user can create a Twitter List that is a manually curated collection of Twitter accounts that are grouped together under the list's topic.}, both relative to a specific topic, are selected as exemplar users.

This approach was assessed but it was proven inappropriate for our study. Twitter lists related to the general topic of fine arts do not reflect the desired elitist nature. These lists mostly contain the Twitter accounts of widely recognized museums, galleries and artists. Hence, a manual approach was adopted to select a relatively small set of exemplar Twitter accounts.

We utilized the following lists of the most influential people and organizations in the art world as they were determined by established magazines and news websites:
\begin{itemize}
  \item ArtReview Power 100 \citep{power100-2015, power100-2016}
  \item artnet news 100 Most Influential People in the Art World \citep{artnet100-2015,artnet100-2016}
  \item Artsy The 20 Most Influential Young Curators in the United States \citep{artsy-cur-US}
  \item Artsy The 20 Most Influential Young Curators in Europe \citep{artsy-cur-EU}
  \item Artsy The 15 Most Influential Art World Cities of 2015 \citep{artsy-cities}
\end{itemize}

The Twitter accounts of the people and organizations included in the above lists were manually entered into the set of exemplar Twitter accounts, $E$. Finally, the set of exemplar Twitter accounts resulted with a size of $|E| = 287$. The exemplar set is comprised of Twitter accounts of museums, galleries, art fairs, art news websites and magazines, auction houses, art foundations, curators, collectors, artists as well as art project spaces. The distinctive factor of the utilized lists when compared to Twitter lists is that they include the most influential entities instead of the most widely recognized. Following, the set of exemplar users will function as the initial seed for populating the user network.

\subsection{Collection of the Exemplars' Friends \& Followers}
\label{collect-friends-followers}
All Twitter accounts that are followed by each exemplar Twitter account in $E$ (i.e. their friends) are collected and form the set $F_E$. The resulting size of this set is $|F_E| = 17,645$. This size represents the unique users that are followed by all exemplar Twitter accounts.

The set $O_E$ was also constructed by collecting the followers of each exemplar Twitter account. Exemplar accounts with more than 200,000 followers were excluded from this procedure. As it will be explained in the next Sections, followers of such exemplar accounts cannot offer significant expertise or influence and therefore are disregarded.

The unique collected followers are $|O_E| = 2,419,865$. It can be immediately noticed that there is a great difference in the size of $|F_E|$ and $|O_E|$. In general, opinion-makers are expected to have a large number of followers \citep{leavitt}. The number of followers of a user indicates the size of the audience for that user and it is commonly termed as the \emph{indegree} of a user \citep{Cha10measuringuser}. Given that exemplar Twitter accounts were manually selected as the most influential people and organizations in the art world it is anticipated that they would have a large number of followers.

\begin{figure*}[!ht]
  \centering
  \includegraphics[width=\textwidth]{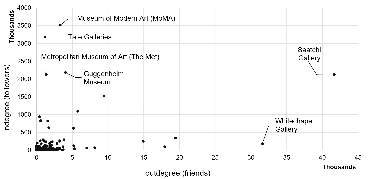}
  \caption{Scatter plot showing the correlation between friends and followers of the exemplar Twitter accounts.}
  \label{fig:scatter}

\end{figure*}

In Figure \ref{fig:scatter} the correlation between friends and followers of exemplar Twitter accounts is shown. It can be observed that are a few outliers regarding the number of their followers or friends. The Museum of Modern Art (MoMA) in New York and the Tate Gallery in London are included in the most visited art museums in the world with millions of annual visitors. The great extent to which these accounts surpass the indegree of all other exemplar Twitter account confirms the tendency of Twitter users to follow widely recognized entities \citep{ICWSM148043}. Twitter accounts with such followers to friends ratio are termed as \emph{content generators} or \emph{opinion makers}. Accounts with a number of friends proportional to their followers are termed as \emph{conversationalists} \citep{leavitt}. This term signifies that they are more interested in engaging into conversations rather than pushing content to other users. Then, as the number of a Twitter account's friends grows and tends to exceed its number of followers, it demonstrates a behavior of a \emph{listener} rather that of a content generator. Finally, users with a near equal number of friends and followers are usually \emph{spammers}. Spammers aggressively follow other users to take advantage of the common habit of Twitter users to follow back their followers. The insights behind the number of followers and friends of a Twitter account will next be utilized to evaluate a user's topic expertise and influence.

\subsection{User Topic Expertise Evaluation}
\label{expertise-evaluation}
In almost every methodology present in the literature for the estimation of a user's topic expertise or influence, a recursive bottom-to-top approach is utilized \citep{GayoAvello20131250}. That is, once the expertise or influence of a Twitter account is evaluated, it is transferred up to the accounts that it follows. In our approach, the user network is built in a reverse manner, that is top-to-bottom. Initially, the users with maximum expertise enter the network. Then, the users with similar or lower expertise, their friends and followers, enter the network. Hence, we will employ an analogous top-to-bottom approach for the topic expertise evaluation since expertise is expected to lower as the network expands.

The topic expertise, $T_u$, for all users $u \in E \cup F_E \cup O_E$ is in the range [0,1]. Initially, the topic expertise of exemplar Twitter accounts is set to the maximum value equal to 1.

Next, the topic expertise of friends of exemplars, $F_{E}$ will be determined by a weighted voting scheme. The notion behind the choice of a weighted voting scheme is that when an exemplar Twitter account follows another account, it is like voting that this other account is of similar expertise with itself. Furthermore, the behavior of an exemplar in making friends will be taken into consideration when their power of vote will be assigned. Hence, exemplars that are more selective in who they make friends will be given more voting power. This way the elitist nature of the user network will be preserved. The total votes each friend account receives will determine its topic expertise.

Formally, the voting power of each exemplar, $W_{E_i}$, is determined by:\smallskip \begin{equation}W_{E_i}=\frac{|O_{E_i}|}{|F_{E_i}|}\end{equation}
The use of the ratio of followers, $|O_{E_i}|$, to friends, $|F_{E_i}|$, is drawn from \cite{leavitt} where it was utilized to characterize a Twitter's account behavior as an opinion maker, a conversationalist, a listener or a spammer.

\begin{table}[!ht]\footnotesize
\centering
\caption{Examples of the voting power given to exemplar Twitter accounts according to their number of followers and friends.}
\label{table:vote-weights}
\begin{tabular*}{\textwidth}{|lL{0.284\textwidth}rrr|}
\rowcolor[HTML]{000000}
{\color[HTML]{FFFFFF} screen name} & {\color[HTML]{FFFFFF} name}                                                                      & {\color[HTML]{FFFFFF} followers} & {\color[HTML]{FFFFFF} friends} & {\color[HTML]{FFFFFF} vote weight} \\ \hline
@MOT\_art\_museum                  & \tiny Museum of Contemporary Art Tokyo                                                                 & 85,087                  & 11                             & 0.43837811                         \\ \hline
@Tate                              & \tiny Tate                                                                                             & 3,180,261               & 1,198                          & 0.15044726                         \\ \hline
@metmuseum                         & \tiny Metropolitan Museum of Art (The Met)                                                             & 2,124,637               & 1,359                          & 0.08860202                         \\ \hline
@centrepompidou                    & \tiny Centre Pompidou                                                                                  & 826,465                 & 569                            & 0.08231719                         \\ \hline
@LACMA                             & \tiny Los Angeles County Museum of Art (LACMA)                                                         & 825,569                 & 647                            & 0.07231484                         \\ \hline
@MuseumModernArt                   & \tiny Museum of Modern Art (MoMA)                                                                      & 3,514,175               & 3,325                          & 0.05989769                         \\ \hline
@Guggenheim                        & \tiny Guggenheim Museum                                                                                & 2,177,316               & 4,079                          & 0.03025144                         \\ \hline
@whitneymuseum                     & \tiny Whitney Museum                                                                                   & 818,721                 & 1,591                          & 0.02916380                          \\ \hline
@MOCAlosangeles                    & \tiny MOCA Los Angeles                                                                                 & 186,464                 & 1,839                          & 0.00574634                         \\ \hline
@akmunroe                          & \tiny Alexandra Munroe (Samsung Senior Curator, Asian Art and Senior Adviser, Global Arts @guggenheim)                             & 10,884                  & 209                            & 0.00295135                         \\ \hline
@saatchi\_gallery                  & \tiny Saatchi Gallery                                                                                  & 2,124,026               & 41,697                         & 0.00288691                         \\ \hline
@hirshhorn                         & \tiny Hirshhorn Museum and Sculpture Garden                                                            & 64,405                  & 1,277                          & 0.00285829                         \\ \hline
@\_TheWhitechapel                  & \tiny Whitechapel Gallery                                                                              & 244,610                 & 14,951                         & 0.00092722                         \\ \hline
@rivolicast                        & \tiny Castello di Rivoli                                                                              & 27,746                  & 1,697                          & 0.00092661                         \\ \hline
@DALcontemporary                   & \tiny Dallas Contemporary                                                                              & 9,387                   & 581                            & 0.00091565                         \\ \hline
@museotamayooax                    & \tiny Museo Rufino Tamayo                                                                              & 21                      & 120                            & 0.00000992\\
\hline
\end{tabular*}
\end{table}

Table \ref{table:vote-weights} gives some descriptive examples that illustrate how the voting power is distributed among exemplars. The Museum of Contemporary Art Tokyo is the exemplar with the highest voting power and the Museo Rufino Tamayo the one with the lowest. The first is highly selective in being friends with another account. The latter has more friends than followers which makes it a listener rather than an opinion maker. It must also be noted that Saatchi Gallery has a voting power very close to the one of Alexandra Munroe and Hirshhorn Museum although the number of their friends and followers are of different magnitude. However, Saatchi Gallery is the exemplar with the highest number of friends which makes it highly unselective.

Following, the topic expertise of each exemplar friend, $T_{F^i_E}$, is evaluated as the sum of all votes casted by exemplars, $E' \subseteq E$, that are friends with $F^i_E$. The total number of friends of all exemplars, $|F_E|$ is used as a normalization factor, so that topic expertise values are in the range $[0,1]$.
\begin{equation}
T_{F^i_E} = \frac{1}{|F_E|}\sum_{E_i \in E'}W_{E_i}
\end{equation}\\
In Figure \ref{table:friends-topic-expertise}, some representative examples of the evaluated topic expertise are shown that validate the proposed methodology.  As it can be seen there are quite a few Twitter accounts that their expertise was evaluated close to 1, that is almost the expertise of exemplars.

\begin{table}[!ht]\footnotesize
\centering
\caption{Examples of the estimated topic expertise for friends of the exemplars after the voting procedure.}
\label{table:friends-topic-expertise}
\begin{tabular*}{0.99\textwidth}{|lL{0.35\textwidth}rr|}
\hline
\rowcolor[HTML]{000000}
{\color[HTML]{FFFFFF} screen\_name} & {\color[HTML]{FFFFFF} name}                              & {\color[HTML]{FFFFFF} topic expertise} & {\color[HTML]{FFFFFF} \# of votes} \\ \hline
@nytimesarts                        & \tiny New York Times Arts                                      & 0.99656318                             & 191                                \\ \hline
@SFMOMA                             & \tiny San Francisco Museum of Modern Art (SFMOMA)              & 0.99594447                             & 165                                \\ \hline
@smithsonian                        & \tiny Smithsonian                                              & 0.99594258                             & 112                                \\ \hline
@walkerartcenter                    & \tiny Walker Art Center                                        & 0.99593147                             & 151                                \\ \hline
@artinfodotcom                      & \tiny BLOUIN ARTINFO                                           & 0.95597441                             & 185                                \\ \hline
@Phaidon                            & \tiny Phaidon (publisher of the creative arts)                 & 0.50419516                             & 91                                 \\ \hline
@MaxAndersonUSA                     & \tiny Maxwell L. Anderson (New Cities Foundation)              & 0.50132903                             & 54                                 \\ \hline
@TheEconomist                       & \tiny The Economist                                            & 0.50120113                             & 81                                 \\ \hline
@NortonSimon                        & \tiny Norton Simon Museum                                      & 0.49955181                             & 38                                 \\ \hline
@SuzanneMalveaux                    & \tiny Suzanne Malveaux (Proud Mom, CNN National Correspondent) & 0.00009885                             & 2                                  \\ \hline
@YinkaShonibare                     & \tiny Yinka Shonibare (London-based artist)                    & 0.00008583                             & 2                                  \\ \hline
@WSJdeals                           & \tiny Wall Street Journal Deals                                & 0.00006692                             & 2                                  \\ \hline
\end{tabular*}
\end{table}

A similar procedure with the above, a weighted voting scheme, will be exploited for the determination of the topic expertise for the followers of exemplar Twitter accounts, $O_{E}$.

An ingoing following connection to an exemplar account is regarded of less importance than an outgoing friend connection. Any Twitter account can follow another one without the need of an approval or confirmation. Thus, most Twitter users, that are not opinion makers, have more friends than followers \citep{ICWSM148043}, i.e. they typically follow others. They decide to follow a Twitter account in a casual manner without necessarily denoting that they really want to read every post they make or that they have genuinely mutual interests \citep{Cha10measuringuser}. For example, 3.53 million users follow the Twitter account of the Museum of Modern Art (MoMA). It is not realistic to anticipate that all 3.53 million users are genuinely interested in modern art or in everything that MoMA posts.

The votes that each exemplar will cast for its followers will signify a vote of confidence in their mutual interest on the topic. Voting power is set to be inversely proportional to the number of followers. This is analogous to the notion that a Twitter account's influence or expertise on the topic is distributed evenly among all of its followers \citep{GayoAvello20131250}. Formally, the voting weight of each exemplar, $W'_{E_i}$, is determined by:\smallskip  \begin{equation}W'_{E_i}=\frac{1}{|O_{E_i}|}\end{equation}
Following, the topic expertise of each follower, $T_{O^i_E}$ in the range $[0,1]$, is evaluated as the sum of all weighted votes of exemplars $E'' \subseteq E$ that are followed by $O^i_E$ as:\smallskip
\begin{equation}
T_{O^i_E} = \left|\frac{|F_{O^i_E}|}{|O_{O^i_E}|}-\frac{|O_{O^i_E}|}{|F_{O^i_E}|}\right|\sum_{E_i \in E''}W'_{E_i}
\end{equation}
The absolute value of the difference of the followers, $|O_{O^i_E}|$, to friends, $|F_{O^i_E}|$, ratio with its inverse is utilized to identify spammers in addition to rewarding vigorous accounts either they are opinion makers or listeners. Spammers are expected to have an absolute difference close to zero since the number of their followers and friends will be almost equal.

\begin{table}[!ht]\footnotesize
\centering
\caption{Examples of the estimated topic expertise for followers of the exemplars after the voting procedure.}
\label{table:followers-topic-expertise}
\begin{tabular*}{\textwidth}{|lL{0.2\textwidth}rrrL{0.05\textwidth}|}
\rowcolor[HTML]{000000}
{\color[HTML]{FFFFFF} screen\_name} & {\color[HTML]{FFFFFF} name / description}                                                                                                                      & {\color[HTML]{FFFFFF} followers} & {\color[HTML]{FFFFFF} friends} & {\color[HTML]{FFFFFF} topic expertise} & {\color[HTML]{FFFFFF} \# of votes} \\ \hline
@ManuelGiraudier                    & \tiny President at Giraudier Group Fine Art                                                                                                       & 26                               & 872                            & 0.943111721                            & 41                                 \\ \hline
@FIAC                               & \tiny Contemporary art fair and outdoor projects in Paris                                                                                                    & 31,627                           & 600                            & 0.939946728                            & 58                                 \\ \hline
@e\_flux                            & \tiny International art network                                                                     & 79,274                           & 1,964                          & 0.767844621                            & 109                                \\ \hline
@josephklibansky                    & \tiny Dutch Artist & 62,521                           & 228                            & 0.711007964                            & 26                                 \\ \hline
@demartinonunzio                    & \tiny Nunzio De Martino (Artist)                                                                                                                                     & 152                              & 1,994                          & 0.696069257                            & 119                                \\ \hline
@CuratorsINTL                       & \tiny Independent Curators International (ICI)                              & 36,323                           & 1,804                          & 0.533850463                            & 91                                 \\ \hline
@MonopolMagazin                     & \tiny Monopol-Magazin für Kunst und Leben aus Berlin                                                                                                                 & 20,252                           & 1,700                          & 0.528308927                            & 97                                 \\ \hline
@MagnumPhotos                       & \tiny Photographic cooperative                                              & 836,499                          & 462                            & 0.525237911                            & 11                                 \\ \hline
@AestheticaMag                      & \tiny Aesthetica Magazine                                                                           & 52,423                           & 8,717                          & 0.333122042                            & 136                                \\ \hline
@AnaVFCH                            & \tiny Personal \#blog // \#Photography                                                                                                             & 426                              & 1,891                          & 0.000356057                            & 8                                  \\ \hline
@love\_pocean                       & \tiny Photographer $\sim$ Lover of Life                                                      & 414                              & 1,382                          & 0.000001485                            & 2                                  \\ \hline
@WOAEstore                          & \tiny WOA E-Store    & 66,694                           & 67,035                         & 0.000000787                            & 36                                 \\ \hline
@pavankpanesar                      & \tiny Pharmacology Graduate                                                                                    & 62                               & 189                            & 0.000000084                            & 1 \\ \hline
\end{tabular*}
\end{table}

In Table \ref{table:followers-topic-expertise} a set of representative examples of the topic expertise evaluation for followers of exemplars is shown. As it can be observed, accounts @ManuelGiraudier and @FIAC have the highest expertise since they mainly followed accounts that are not widely recognized and possess a higher voting power. On the other hand, although account @e\_flux follows almost half the exemplar accounts its expertise is lower. Accounts like @AnaVFCH, @love\_pocean and @pavankpanesar that follow a very small number of the exemplars and the most widely recognized obtain a very low topic expertise value. Finally, spam accounts like the @WOAEstore also receive a very low topic expertise value.

\subsection{User Topic Influence Evaluation}
\label{influence-evaluation}
Many of the methodologies present in the literature measure influence in a user network with metrics similar to the ones we utilized previously for the topic expertise evaluation \citep{leavitt, GayoAvello20131250}. Certainly, a user's expertise and influence are highly correlated. Besides, many studies conclude that measuring influence in a topic specific network is more accurate than globally \citep{Weng:2010:TFT:1718487.1718520}. In the context of our study, we are only interested in an elitist topic-specific network of users. That is, a network that will include a rather limited number of users with maximum expertise rather than a network that attempts to be as complete as possible. Moreover, as it was defined in Section \ref{artmarket}, we are seeking to evaluate the socially constructed aesthetic and social values integrated in an artist's name. In conclusion, the proposed user topic influence evaluation will endeavor to measure the user's contribution to the social construction of aesthetic and social values.

\cite{Cha10measuringuser} state that there are three activities that represent different types of influence:

\begin{description}
  \item[\textbf{indegree influence}] the number of followers of a user. However, it was found to indicate the user's popularity rather than its ability to engage audience.
  \item[\textbf{retweet influence}] the number of retweets that contain one's name. It indicates the ability to generate content.
  \item[\textbf{mention influence}] the number of mentions that contain one's name. It indicates the ability to engage in conversations.
\end{description}

They also conclude that retweets are driven by the content value of a tweet and mentions are driven by the name value of the user. Thus, the aesthetic value will be associated with retweet influence and the social value with mention influence.

\begin{table}[!ht]\footnotesize
\centering
\caption{Examples of the retweet and mention influence of exemplar accounts.}
\label{table:exemplar-influence}
\begin{tabular*}{\textwidth}{|lL{0.295\textwidth}rrr|}
\hline
\rowcolor[HTML]{000000}
{\color[HTML]{FFFFFF} screen name} & {\color[HTML]{FFFFFF} name}          & {\color[HTML]{FFFFFF} followers} & {\color[HTML]{FFFFFF} retweets} & {\color[HTML]{FFFFFF} mentions} \\ \hline
@Tate                              & \tiny Tate                                 & 3,180,261                        & 8,494                           & 1,521                           \\ \hline
@saatchi\_gallery                  & \tiny Saatchi Gallery                      & 2,124,026                        & 5,270                           & 37                              \\ \hline
@MuseumModernArt                   & \tiny Museum of Modern Art (MoMA)          & 3,514,175                        & 4,218                           & 372                             \\ \hline
@metmuseum                         & \tiny Metropolitan Museum of Art (The Met) & 2,124,637                        & 4,311                           & 224                             \\ \hline
@Guggenheim                        & \tiny Guggenheim Museum                    & 2,177,316                        & 2,435                           & 437                             \\ \hline
@Sothebys                          & \tiny Sotheby's                            & 79,447                           & 2,574                           & 234                             \\ \hline
@aiww                              & \tiny Ai Weiwei                            & 338,612                          & 2,212                           & 585                             \\ \hline
@LACMA                             & \tiny Los Angeles County Museum of Art     & 825,569                          & 2,221                           & 146                             \\ \hline
@TheBroad                          & \tiny The Broad                            & 21,851                           & 1,663                           & 509                             \\ \hline
@GettyMuseum                       & \tiny J. Paul Getty Museum                 & 1,092,473                        & 1,003                           & 93                              \\ \hline
@Gagosian                          & \tiny Gagosian Galleries                   & 248,046                          & 422                             & 175                             \\ \hline
@whitneymuseum                     & \tiny Whitney Museum                       & 818,721                          & 745                             & 216                             \\ \hline
@\_WhiteCube                       & \tiny White Cube Gallery                   & 96,502                           & 518                             & 172                             \\ \hline
\end{tabular*}
\end{table}

In Table \ref{table:exemplar-influence}, the exemplar accounts with the highest retweet and mention influence are shown. It can be observed that an account's influence is not directly relevant to its number of followers. Tate and MoMA have approximately the same number of followers but their influence is significantly different. Furthermore, retweet and mention influence are also not directly relevant. For example, Saatchi Gallery has a a high number of retweets but on the other hand an unexpectedly low number of mentions. However, it should be stressed out that influence measurements stemmed from the collected set of 2.6 million tweets related to the specific 548 artists considered in our study. Hence, the presented influence metrics are relative to those specific artists that represent only a fragment of the art world.

\begin{table}[!ht]\footnotesize
\centering
\caption{Examples of the retweet and mention influence of friends of exemplar accounts.}
\label{table:friends-influence}
\begin{tabular*}{\textwidth}{|lL{0.2\textwidth}rL{0.05\textwidth}rr|}
\hline
\rowcolor[HTML]{000000}
{\color[HTML]{FFFFFF} screen name} & {\color[HTML]{FFFFFF} name / description}                                                          & {\color[HTML]{FFFFFF} topic expertise} & {\color[HTML]{FFFFFF} \# of votes} & {\color[HTML]{FFFFFF} retweets} & {\color[HTML]{FFFFFF} mentions} \\ \hline
@HISTORY                           & \tiny Official HISTORY® Twitter. & 0.04155380                             & 4                                  & 40,505                          & 246                             \\ \hline
@Argy\_Papa\_                      & \tiny 20th + 21st century art + artists                                                                  & 0.00621794                             & 3                                  & 32,450                          & 246                             \\ \hline
@YouTube                           & \tiny YouTube                                                                                            & 0.11137936                             & 24                                 & 1,474                           & 9,017                           \\ \hline
@Etsy                              & \tiny Etsy. The marketplace we make together.                                                            & 0.04092495                             & 13                                 & 1,423                           & 3,100                           \\ \hline
@nytimesarts                       & \tiny New York Times Arts                                                                                & 0.99656318                             & 191                                & 3,470                           & 102                             \\ \hline
@SFMOMA                            & \tiny San Francisco Museum of Modern Art                                                        & 0.99594447                             & 165                                & 1,131                           & 193                             \\ \hline
@smithsonian                       & \tiny Smithsonian                                                                                        & 0.99594258                             & 112                                & 509                             & 86                              \\ \hline
@walkerartcenter                   & \tiny Walker Art Center                                                                                  & 0.99593147                             & 151                                & 133                             & 5                               \\ \hline
@artinfodotcom                     & \tiny BLOUIN ARTINFO                                                                                     & 0.95597441                             & 185                                & 939                             & 82                              \\ \hline
@HuffPostArts                      & \tiny HuffPost Culture                                                                                   & 0.74099603                             & 138                                & 2,099                           & 333                             \\ \hline
\end{tabular*}
\end{table}

\begin{table}[!ht]\footnotesize
\centering
\caption{Examples of the retweet and mention influence of followers of exemplar accounts.}
\label{table:followers-influence}
\begin{tabular*}{\textwidth}{|lL{0.18\textwidth}rL{0.05\textwidth}rr|}
\hline
\rowcolor[HTML]{000000}
{\color[HTML]{FFFFFF} screen name} & {\color[HTML]{FFFFFF} name / description}                                                                                                                      & {\color[HTML]{FFFFFF} topic expertise} & {\color[HTML]{FFFFFF} \# of votes} & {\color[HTML]{FFFFFF} retweets} & {\color[HTML]{FFFFFF} mentions} \\ \hline
@GoogleExpertUK                    & \tiny Susan Dolan. Google Expert                                                                                           & 0.006582341                            & 77                                 & 10,020                          & 1,715                           \\ \hline
@\_\_\_\_NL                        & \tiny Nans Lombard. Contemporary Waste.                                                                                                                              & 0.013051074                            & 22                                 & 4,001                           & 213                             \\ \hline
@ stefano\_pesce                   & \tiny ART COLLECTION \& EXHIBITION management                                                                                                                        & 0.012907562                            & 53                                 & 1,489                           & 74                              \\ \hline
@ManuelGiraudier                   & \tiny President at Giraudier Group Fine Art                                                                                                     & 0.943111721                            & 41                                 & 3,470                           & 102                             \\ \hline
@FIAC                              & \tiny Contemporary art fair and outdoor projects in Paris                                                                                                     & 0.939946728                            & 58                                 & 1,131                           & 193                             \\ \hline
@e\_flux                           & \tiny International art network          & 0.767844621                            & 109                                & 509                             & 86                              \\ \hline
@josephklibansky                   & \tiny Dutch Artist & 0.711007964                            & 26                                 & 133                             & 5                               \\ \hline
@demartinonunzio                   & \tiny Nunzio De Martino (Artist)                                                                                                                                     & 0.696069257                            & 119                                & 939                             & 82                              \\ \hline
\end{tabular*}
\end{table}
In Tables \ref{table:friends-influence} and \ref{table:followers-influence}, the retweet and mention influence of friends and followers of exemplar accounts is shown. In both cases, there are accounts that were evaluated with a very low topic expertise that exhibit the highest influence. Such accounts are content generators; they have many followers and post many tweets. For example, the History channel's twitter account posts quite often quotes and stories about very well-known artists and many of its 1.5 million followers tend to retweet these posts. On the other hand, numerous users share links to YouTube videos related to artists with Twitter posts where they also tend to mention the name of YouTube's twitter account. Hence, the high retweet influence of the History channel and the high mention influence of YouTube. Though, in our study retweet and mention influence is utilized to determine the aesthetic and social value. Consequently, the total aesthetic and social influence, $I_u$, for each user $u \in E \cup F_E \cup O_E$ will be in proportion to its topic expertise, $T_u$, to eliminate the influence of users like YouTube or the History channel. Formally, the influence, $I_u$, is determined by:
\begin{equation}
I_u = T_u(R_u+M_u)
\end{equation}\\
where $R_u$ is the retweet count and $M_u$ is the mention count that are considered of equal importance. The  influence values, $I_u$, scaled to the range $[0,10]$ to threshold their effect will be later utilized to weight each tweet when artist rankings are evaluated.

\section{Results}
Previous sections described the proposed methodology for an artist ranking system that included the following steps:
\begin{itemize}
  \item collect Twitter posts related to 548 artists,
  \item clean retrieved tweets with the use of the LDA topic inference algorithm with aggregation,
  \item construct a topic-specific user network comprised of manually selected exemplar Twitter accounts as well as their friends and followers,
  \item evaluate users' expertise in the network
  \item evaluate users' influence in the network
\end{itemize}

Following, the artist rankings that resulted from our proposed methodology will be presented and discussed. In all rankings only the top 20 artists will be shown for clarity purposes.

\subsection{Artist ranking based on LDA with aggregation}
Initially, the artist ranking based only on the frequency of retrieved tweets is shown. In Table \ref{table:rank-lda}, the ranking based on the tweet frequency of all retrieved tweets is presented as well as after the LDA topic inference algorithm with aggregation is applied as described in Section \ref{data-cleaning}.

\begin{table}[!ht]\footnotesize
\centering
\caption{Artist ranking based only on the frequency of all retrieved tweets and after LDA topic identification was performed.}
\label{table:rank-lda}
\begin{tabular}[t]{|r|l|r|}
\multicolumn{3}{c}{\textbf{Retrieved}}\\
\hline
\rowcolor[HTML]{000000}
{\color[HTML]{FFFFFF} rank} & {\color[HTML]{FFFFFF} artist} & {\color[HTML]{FFFFFF} tweets} \\ \hline
1                           & Vincent van Gogh              & 476,879                             \\ \hline
2                           & Pablo Picasso                 & 317,845                             \\ \hline
3                           & Claude Monet                  & 196,317                             \\ \hline
4                           & Claudio Bravo                 & 161,168                             \\ \hline
5                           & Andy Warhol                   & 121,964                             \\ \hline
6                           & Banksy                        & 110,128                             \\ \hline
7                           & Salvador Dali                 & 74,014                              \\ \hline
8                           & Edgar Degas                   & 60,171                              \\ \hline
9                           & Yoko Ono                      & 53,758                              \\ \hline
10                          & Edvard Munch                  & 45,615                              \\ \hline
11                          & Henri Matisse                 & 45,488                              \\ \hline
12                          & Francis Bacon                 & 42,115                              \\ \hline
13                          & Gustav Klimt                  & 34,187                              \\ \hline
14                          & Jean-Michel Basquiat          & 31,068                              \\ \hline
15                          & Wassily Kandinsky             & 28,023                              \\ \hline
16                          & Paul Klee                     & 24,951                              \\ \hline
17                          & Christo                       & 21,142                              \\ \hline
18                          & Jackson Pollock               & 20,847                              \\ \hline
19                          & Rembrandt van Rijn            & 20,648                              \\ \hline
20                          & Mark Rothko                   & 20,487                              \\ \hline
\end{tabular}
\begin{tabular}[t]{|r|l|r|}
\multicolumn{3}{c}{\textbf{LDA with aggregation}}\\
\hline
\rowcolor[HTML]{000000}
{\color[HTML]{FFFFFF} rank} & {\color[HTML]{FFFFFF} artist} & {\color[HTML]{FFFFFF} tweets} \\ \hline
1                           & Vincent van Gogh            & 26,391                              \\ \hline
2                           & Pablo Picasso               & 19,374                              \\ \hline
3                           & Andy Warhol                 & 18,321                              \\ \hline
4                           & Claude Monet                & 9,693                               \\ \hline
5                           & Banksy                      & 9,249                               \\ \hline
6                           & Claudio Bravo               & 7,089                               \\ \hline
7                           & Salvador Dali               & 6,978                               \\ \hline
8                           & Edgar Degas                 & 6,891                               \\ \hline
9                           & Edvard Munch                & 6,579                               \\ \hline
10                          & Francis Bacon               & 6,513                               \\ \hline
11                          & Henri Matisse               & 5,862                               \\ \hline
12                          & Gustav Klimt                & 5,856                               \\ \hline
13                          & Jean-Michel Basquiat        & 5,796                               \\ \hline
14                          & Yoko Ono                    & 5,487                               \\ \hline
15                          & Wassily Kandinsky           & 5,304                               \\ \hline
16                          & Paul Klee                   & 5,289                               \\ \hline
17                          & Jackson Pollock             & 5,172                               \\ \hline
18                          & Rembrandt van Rijn          & 4,989                               \\ \hline
19                          & Mark Rothko                 & 4,689                               \\ \hline
20                          & Man Ray                     & 4,428                               \\ \hline
\end{tabular}

\end{table}

When the LDA with aggregation methodology was applied almost 75\% of retrieved tweets were rejected as irrelevant. It is not unusual for such a big percentage of data to be rejected after topic modelling is applied \citep{Weng:2010:TFT:1718487.1718520}. In Section \ref{data-cleaning}, the main issues related to word polysemy and synonymy that lead to redundant retrieved data were highlighted. Indicative examples on the reasons for rejecting a great number of tweets after the LDA with aggregation algorithm is applied are:
\begin{itemize}
  \item synonymy of the artist Claudio Bravo with the footballer,
  \item synonymy of the artist Christo with the video game character,
  \item news media tweets reporting the retrieval of stolen van Gogh paintings,
  \item Yoko Ono tweets related to her work as a musician.
\end{itemize}

Nevertheless, there are still noisy data present in the ranking after LDA with aggregation is applied. For example, there is still a significant number of tweets related to Claudio Bravo the footballer that could not be identified as sports related. This is mainly due to the significant number of users that have posted only a single tweet; in which case the LDA with aggregation cannot perform well. Thus, Claudio Bravo moves down only two positions in the ranking; Yoko Ono moves down five positions; Christo is no longer in the top 20 and van Gogh still remains in the first position.

In the following section, only tweets from users in a topic-specific network are considered to determine artist rankings to eliminate noisy data.

\subsection{Artist ranking based on the evaluated user expertise}
The process for the construction of a topic-specific user network was detailed in Section \ref{user-network}. Initially, a set of manually selected exemplar accounts is created to represent the most important users in the art world since our goal is to build an elitist user network. Then, the user network construction is completed with the collection of the friends and followers of exemplar accounts.

\begin{figure*}[!ht]
\centering
  \includegraphics[width=\textwidth]{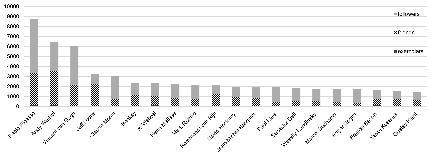}
\caption{Artist ranking based only on the frequency of retrieved tweets from all users in the topic-specific network.}
\label{fig:network-all}
\end{figure*}

In Figure \ref{fig:network-all}, the ranking based only on the frequency of retrieved tweets from all users in the topic-specific network is shown. It can be observed that Claudio Bravo is no longer present in the top 20 since almost all retrieved tweets were referring to the footballer. Many of the van Gogh related tweets regarding the news about the retrieval of his stolen paintings were not by users in the network and therefore not evaluated in the ranking. Thus, now he holds the 3rd position. Many other differences can be also observed in the current ranking:
\begin{itemize}
  \item Salvador Dali, Edgar Degas, Francis Bacon and Gustav Klimt move down over seven positions in the ranking,
  \item Edvard Munch, Yoko Ono, Jackson Pollock and Man Ray are no longer present in the top 20,
  \item Jeff Koons, Ai Weiwei, David Hockney, Paul Klee, Marcel Duchamp and Yayoi Kusama enter the top 20.
\end{itemize}

The total number of tweets considered in this ranking was further reduced by 54\%. However, only 92 artists are not mentioned at all from the constructed topic-specific user network. These 92 artists were mentioned in only 1512 tweets out of the total 2.6 million originally retrieved. Hence, we can deduce that the topic-specific network produces a reliable sample data set of tweets for our study.

Moreover, the utilization of the topic-specific user network provides a valuable insight on what type of users mostly tweet about each artist. It is apparent in Figure \ref{fig:network-all} that the highest volume of tweets is from followers since they are the most populous group of users. It is most interesting though to notice that followers post predominantly about the most widely recognized artists: Picasso, Warhol and van Gogh. This validates our claim while constructing the user network that followers are of lesser importance than friends of exemplars. Therefore, it can be said that the set of followers represents the general public opinion in the art world.

\begin{figure*}[!ht]
\centering
  \includegraphics[width=\textwidth]{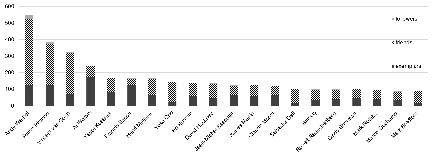}
\caption{Artist ranking based only on the frequency of retrieved tweets from users in the topic-specific network with expertise $>0.3$.}
\label{fig:network03}
\end{figure*}
\begin{figure*}[!ht]
\centering
  \includegraphics[width=\textwidth]{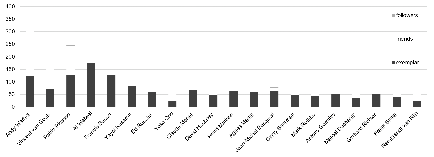}
\caption{Artist ranking based only on the frequency of retrieved tweets from users in the topic-specific network with expertise $>0.5$.}
\label{fig:network05}
\end{figure*}
\begin{figure*}[!ht]
\centering
  \includegraphics[width=\textwidth]{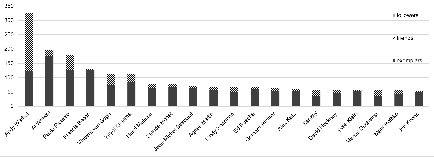}
\caption{Artist ranking based only on the frequency of retrieved tweets from users in the topic-specific network with expertise $>0.7$.}
\label{fig:network07}
\end{figure*}

Following, in Figures \ref{fig:network03}, \ref{fig:network05} and \ref{fig:network07} the artist ranking is shown when only tweets from users with an evaluated expertise of over $0.3$, $0.5$ and $0.7$, respectively, are considered. It can be observed that as the user expertise raises, the contribution of followers in the ranking is almost eliminated whereas the exemplars' contribution becomes authoritative. This aspect is highly desired while evaluating artist rankings, in view of the already highlighted fact that the art world is elitist.

Furthermore, it can be noticed that as the considered user expertise raises the artists present in the ranking is significantly different. There are only 7 artists present both in the ranking with tweets from users with an expertise of over $0.7$, shown in Figure \ref{fig:network07}, and the ranking after LDA with aggregation was applied, shown in Table \ref{table:rank-lda}. The are important differences even when the later shown rankings that consider tweets from users in the topic-specific network is considered. This feature further highlights the fact that different type of users talk about different artists.

In the following section, where the evaluated influence for each user in the topic-specific network is utilized to determine artist rankings the effect of the type of users that talk about artists is further enhanced.

\subsection{Artist ranking based on the evaluated user expertise and influence}
\label{results-influence}
The user influence was evaluated using the retweet and mention count as described in Section \ref{influence-evaluation}. In this study, user influence is exploited to suggest the inherent cultural values (aesthetic and social) in an artist's name. Thus, the influence of a twitterer is used to pose the importance of a tweet in terms of cultural value. Hence, not all tweets contribute equally when counting the frequency of tweets that mention an artist's name. The scaled user influence, $I_u$, is used to weight the importance of a tweet.

\begin{figure}[!ht]
\centering
  \includegraphics[width=\textwidth]{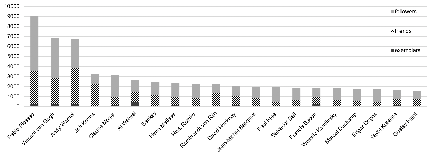}
\caption{Artist ranking based on the influence of retrieved tweets from all users in the topic-specific network.}
\label{fig:rank-influence-all}
\end{figure}

In Figure \ref{fig:rank-influence-all}, the artist ranking based on the influence of retrieved tweets from all users in the topic-specific network is given. The obtained ranking is almost identical to the one shown in Figure \ref{fig:network-all} where only the frequency of retrieved tweets from all users in the topic-specific network was considered. In this case, the impact of influence is minimal due to high volume of evaluated tweets by followers.

\begin{figure}[!ht]
\centering
  \includegraphics[width=\textwidth]{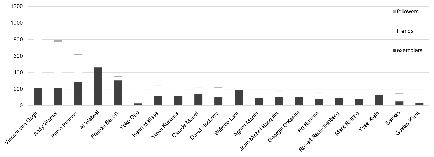}
\caption{Artist ranking based on the influence of retrieved tweets from users in the topic-specific network with expertise $>0.3$.}
\label{fig:rank-influence-03}
\end{figure}

When we compare the rankings only from users with an evaluated expertise of over $0.3$ based on influence, shown in Figure \ref{fig:rank-influence-03}, with the ones based on frequency, shown previously in Figure \ref{fig:network03}, the following key observations can be made:
\begin{itemize}
  \item Vincent van Gogh moves to the 1st place. The van Gogh Museum had a high number of retweets and mentions due to the news about the retrieved stolen paintings. This  led into an evaluation of high influence. Furthermore, since the van Gogh Museum is an artist dedicated museum it posts tweets about van Gogh daily.
  \item Wifredo Lam appeared in the 11th position of the ranking and Georgia O'Keeffe in the 14th position. Tate Modern organized a periodic exhibition for Wifredo Lam that opened on September 14th, 2016 and one for Georgia O'Keeffe that opened on July 6th. Tate Modern is the user with the highest influence and made many posts about these exhibitions which were also retweeted by numerous other users in the network.
\end{itemize}

\begin{figure}[!ht]
\centering
  \includegraphics[width=\textwidth]{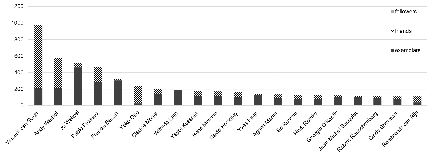}
\caption{Artist ranking based on the influence of retrieved tweets from users in the topic-specific network with expertise $>0.5$.}
\label{fig:rank-influence-05}
\end{figure}
\begin{figure}[!ht]
\centering
  \includegraphics[width=\textwidth]{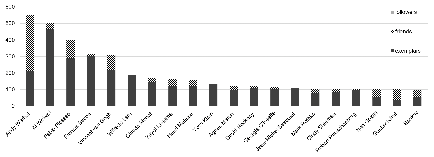}
\caption{Artist ranking based on the influence of retrieved tweets from users in the topic-specific network with expertise $>0.7$.}
\label{fig:rank-influence-07}
\end{figure}

When the influence only from users with an expertise of more than $0.5$, shown in Figure \ref{fig:rank-influence-05}, no significant changes can be observed in the ranking. However, when an expertise of more than $0.7$ is considered, shown in Figure \ref{fig:rank-influence-07}, it can be noticed that:
\begin{itemize}
  \item Vincent van Gogh moves back to the 5th position. The van Gogh Museum's expertise was evaluated just under $0.7$ and therefore its tweets do not contribute to the ranking. Thus, only what other users post is evaluated to rank van Gogh.
  \item Yoko Ono is no longer present in the top 20. Yoko Ono has a personal Twitter account that exists in the user network as a friend of exemplars. Her account's expertise was also evaluated just under $0.7$ and therefore posts originating from her own account are not considered in the evaluation.
  \item Nan Goldin appears in the top 20 because of an exhibition held at MoMA that is also talked about many other influential users in the network like the NY Times Art, Artsy, etc.
  \item Yves Klein moves up seven positions when compared with the ranking shown in Figure \ref{fig:network07} where an expertise of over 0.7 but without influence considered. The exhibition held at Tate Liverpool that opened on October 21st determined this shift.
\end{itemize}

To conclude, the desired features of an elitist ranking system, as stated in the beginning of this paper, are evident in the presented results when a high expertise and influence of users are considered. The effect of general comments and widely recognized artist name mention has been limited. On the other hand, the effect of mentions from authoritative users is augmented where they are mainly initiated from exhibition events. Undoubtedly, certain limitations have also been identified that will be discussed in the following Sections.

\begin{table}[!ht]\footnotesize
\centering
\caption{The percentage of artists that the proposed system was able to rank for each compared ranking system and each period of art.}
\label{table:rank-comparison}
\begin{tabular}{|l|r|r|r|r|}
\hline
\rowcolor[HTML]{000000}
{\color[HTML]{FFFFFF} }                  & \multicolumn{2}{c|}{\cellcolor[HTML]{000000}{\color[HTML]{FFFFFF} artfacts}}                                               & \multicolumn{2}{c|}{\cellcolor[HTML]{000000}{\color[HTML]{FFFFFF} artprice}}                               \\ \hline
\rowcolor[HTML]{C0C0C0}
                                         & \multicolumn{1}{l|}{\cellcolor[HTML]{C0C0C0}artists}                 & \multicolumn{1}{l|}{\cellcolor[HTML]{C0C0C0}ranked} & \multicolumn{1}{l|}{\cellcolor[HTML]{C0C0C0}artists} & \multicolumn{1}{l|}{\cellcolor[HTML]{C0C0C0}ranked} \\ \hline
\cellcolor[HTML]{C0C0C0}Old Masters      & 0.00\%                                                               & \multicolumn{1}{c|}{-}                              & 10.60\%                                              & 1.89\%                                              \\ \hline
\cellcolor[HTML]{C0C0C0}19th Century Art & 0.00\%                                                               & \multicolumn{1}{c|}{-}                              & 7.20\%                                               & 30.56\%                                             \\ \hline
\cellcolor[HTML]{C0C0C0}Modern Art       & 13.00\%                                                              & 92.31\%                                             & 42.80\%                                              & 18.69\%                                             \\ \hline
\cellcolor[HTML]{C0C0C0}Post-War Art     & 42.00\%                                                              & 57.14\%                                             & 24.20\%                                              & 29.75\%                                             \\ \hline
\cellcolor[HTML]{C0C0C0}Contemporary Art & 43.00\%                                                              & 62.79\%                                             & 15.20\%                                              & 38.16\%                                             \\ \hline
\rowcolor[HTML]{000000}
{\color[HTML]{FFFFFF} Total}             & \multicolumn{1}{l|}{\cellcolor[HTML]{000000}{\color[HTML]{FFFFFF} }} & {\color[HTML]{FFFFFF} 63.00\%}                      & {\color[HTML]{FFFFFF} }                              & {\color[HTML]{FFFFFF} 23.40\%}                      \\ \hline
\end{tabular}
\end{table}

\subsection{Comparison with other rankings}
The proposed ranking system will be compared against two well known rankings: the artprice Top 500 artists by auction revenue in 2015 \citep{rama2016} and the Artfacts.Net Top 100 \citep{artfacts-top100}. However, a direct comparison cannot be performed. The foremost cause is that the data utilized in these two rankings refer to different periods of time. Our data were collected for a duration of 4 months, from July 2016 to November 2016. The artprice ranking refers to auction sales data in 2015 and the artfacts ranking to accumulated data up to the beginning of 2016. Consequently, data collected for a much longer period of time are required to be able to make a direct comparison that refers to the same time period.

Nonetheless, a qualitative comparison against the other two rankings will be attempted. In Table \ref{table:rank-comparison}, the percentage of artists for which the proposed system collected enough data and was able to rank them is shown for each period of art\footnote{The periods of art are defined by the year an artist was born, as used in the artprice ranking: \begin{itemize}
  \item Old Masters: works by artists born before 1760.
  \item 19th Century Art: works by artists born between 1760 and 1860.
  \item Modern Art: works by artists born between 1860 and 1920.
  \item Post-War Art: works by artists born between 1920 and 1945.
  \item Contemporary Art: works by artists born after 1945.
\end{itemize}}. Initially, it should be noticed that the artfacts and artprice rankings are very different. The artfacts Top 100 is comprised of artists primarily from the Post-War and Contemporary art period. On the other hand, in the artprice ranking almost half of the artists are from the Modern Art period. As it has been noted in the beginning of this paper, in Section \ref{artmarket}, the primary and secondary art market are different in many ways and this is reflected in the two rankings. The proposed system collected enough data and was able to rank 63\% of the artists included in the artfacts Top 100 but only 23.40\% of the ones included in the artprice ranking.

There are two key properties that enable the proposed system to rank an artist: the retrieved data and the type of users that belong in the topic-specific user network. Consequently, more research is required to deduce whether a different network of users or different type of data are required for the secondary art market considered in the artprice ranking. An important factor that needs also to be considered is that China accounted for 30\% of the annual action revenue in the global Art Market \citep{rama2016}. However, almost all major Chinese auction houses do not have a Twitter account and as a result the users interested in these auctions were not represented in the constructed topic-specific network. 

\begin{table}[!ht]\footnotesize
\centering
\caption{Comparison with the artfacts and artprice rankings for the artists present in the top 20 of the proposed system.}
\label{table:rank_compare}
\begin{tabular}{|r|l|r|r|}
\hline
\rowcolor[HTML]{000000}
\multicolumn{1}{|l|}{\cellcolor[HTML]{000000}{\color[HTML]{FFFFFF} }} & {\color[HTML]{FFFFFF} artist} & \multicolumn{1}{c|}{\cellcolor[HTML]{000000}{\color[HTML]{FFFFFF} artfacts}} & \multicolumn{1}{c|}{\cellcolor[HTML]{000000}{\color[HTML]{FFFFFF} artprice}} \\ \hline
\rowcolor[HTML]{000000}
\multicolumn{1}{|l|}{\cellcolor[HTML]{000000}{\color[HTML]{FFFFFF} }} & {\color[HTML]{FFFFFF} }       & \multicolumn{1}{c|}{\cellcolor[HTML]{000000}{\color[HTML]{FFFFFF} rank}}     & \multicolumn{1}{c|}{\cellcolor[HTML]{000000}{\color[HTML]{FFFFFF} rank}}     \\ \hline
1                                                                     & Andy Warhol                   & 1                                                                            & 2                                                                            \\ \hline
2                                                                     & Ai Weiwei                     & 23                                                                           & 120                                                                          \\ \hline
3                                                                     & Pablo Picasso                 & 2                                                                            & 1                                                                            \\ \hline
4                                                                     & Francis Bacon                 & 438                                                                          & 6                                                                            \\ \hline
5                                                                     & Vincent van Gogh              & 238                                                                          & 15                                                                           \\ \hline
6                                                                     & Wifredo Lam                   & 858                                                                          & 165                                                                          \\ \hline
7                                                                     & Claude Monet                  & 228                                                                          & 3                                                                            \\ \hline
8                                                                     & Yayoi Kusama                  & 33                                                                           & 42                                                                           \\ \hline
9                                                                     & Henri Matisse                 & 47                                                                           & 25                                                                           \\ \hline
10                                                                    & Yves Klein                    & 119                                                                          & 38                                                                           \\ \hline
11                                                                    & Agnes Martin                  & 249                                                                          & 106                                                                          \\ \hline
12                                                                    & David Hockney                 & 61                                                                           & 114                                                                          \\ \hline
13                                                                    & Georgia O'Keeffe              & 491                                                                          & 111                                                                          \\ \hline
14                                                                    & Jean-Michel Basquiat          & 221                                                                          & 17                                                                           \\ \hline
15                                                                    & Mark Rothko                   & 292                                                                          & 8                                                                            \\ \hline
16                                                                    & Cindy Sherman                 & 6                                                                            & 214                                                                          \\ \hline
17                                                                    & Robert Rauschenberg           & 12                                                                           & 58                                                                           \\ \hline
18                                                                    & Nan Goldin                    & 54                                                                           & \multicolumn{1}{c|}{-}                                                       \\ \hline
19                                                                    & Gustav Klimt                  & 598                                                                          & 54                                                                           \\ \hline
20                                                                    & Banksy                        & 4113                                                                         & 352                                                                          \\ \hline
\end{tabular}
\end{table}

On the other hand, most of the artists present in the artfacts Top 100 were ranked by the proposed system. More importantly, the discussion of the results in Section \ref{results-influence} provides evidence that the proposed system ranks artists based on their exhibition success as it is the case with the artfacts ranking system. In Table \ref{table:rank_compare}, the artfacts and artprice ranking for the artists present in the top 20 of the proposed system is shown. The common characteristic of all rankings is that Andy Warhol and Pablo Picasso are in the top positions. For other artists there is a great difference in the position they occupy in each ranking. This is expected since the artprice ranking is based on auction turnover, the artfacts on exhibition success and the proposed system measures exhibition success by means of reputation success. Moreover, each ranking utilizes data from a different period of time. 

Nevertheless, the case of the artist Banksy should be pointed out. Banksy is a street artist and although he has international recognition and a significant auction turnover that places him in the artprice ranking, he appears in an extremely low position in the artfacts ranking. As the case of Banksy is discussed in \citep{artfacts-interview}, his very low position in the artfacts ranking is due to the different type of art he makes that is not well represented in the registered exhibition spaces and data in the artfacts database. It is promising that the proposed system was able to rank more appropriately Banksy since influential users talk about his work although he does not hold exhibitions in established museums or galleries. Another example is the case of Nan Goldin who is ranked in a high position in the artfacts ranking but is not present in the artprice top 500. Again in this case the proposed system ranked Nan Goldin appropriately although her annual auction turnover is not as high but she is appreciated and recognized in the primary market. For the remaining artists, their position in the ranking of the proposed system was determined by certain events that occurred during the time period that data was collected. Therefore, the accuracy of the proposed system cannot be determined since there are no data that reflect the exact time period. 

As a result, the presented preliminary results are very promising since they exhibit the ability of the proposed system to collect data and measure the reputation and success of artists from a diverse collection of sources that can reflect the great diversity present in the global art world. More data have to be collected though to be able to make a direct comparison with the other two rankings. 

In conclusion, the proposed system can offer two main advantages over the other considered ranking systems. The first one is that it can provide rankings that reflect the present time. The two other systems update their rankings quarterly or even yearly due to the demanding process of manually collecting data. The proposed system is able to continuously integrate newly collected data into the rankings. Additionally, it is also able to present rankings based on accumulated data over time or only on data collected during a specified period of time that is of interest. The other significant advantage the proposed system can exhibit is that it can provide detailed insights on how rankings were evaluated. Specific events that contributed significantly in an artist's ranking can be identified. Thus, the potential user of the system can further evaluate the presented rankings based on his/her specific interests.

\section{Conclusions \& Future Work}
In this paper, a social data mining methodology was proposed to rank artists. The proposed ranking system takes into account the particularities of the art market. The main difficulties and differentiations of the art economy when compared to other economies are summarized below:
\begin{itemize}
  \item there are no publicly available price data,
  \item the market value of an artwork is dependent on its inherent cultural value,
  \item the cultural value is socially constructed by elite social groups with higher cultural status or higher purchasing power,
  \item the features and structure of the primary and secondary market are different in many ways. 
\end{itemize}

The proposed system addressed the above issues with the construction of an elitist topic-specific user network. The evaluated expertise and influence of users in the network is utilized to estimate the cultural value of an artist and hence its final rank. To the best of our knowledge, this is the first attempt to mine social media to extract quantitative and qualitative data for the art market.

The presented ranking results demonstrate the applicability of the proposed approach. The methodology for the construction of the topic-specific user network was shown to reflect the elitist nature of the art world. The contribution of the general public opinion for widely recognized artists was minimized whereas the contribution of certain influential users was authoritative for the final artist ranking determination.

A comparison with two other ranking systems was performed to highlight the advantages of the proposed methodology as well as topics for further research and improvement. It was deduced that our proposed methodology cannot represent well all the characteristics that govern the secondary market and especially the Chinese art market. Conversely, promising results were indicated regarding the measurement of exhibition success that largely governs the primary art market. The accuracy of the exhibition success measurement cannot be evaluated since there is no ``ground truth'' available. Other ways, possibly with the participation of art market experts, will have to be considered in future work.

Two main advantages of the proposed system were identified. The first one is that it does not rely on manual collection of data to estimate rankings, as it is the case with other systems currently available. Hence, rankings can be updated continuously to signify current trends in the art market. The second core advantage is that potential users of the system can explore the events that had the greatest impact on ranking results for further assessment based on their particular interests.

Finally, our analysis indicates quite a few topics for future research. Firstly, more data have to be collected for a longer period of time and for a larger number of artists to further validate the obtained results. Moreover, alternative ways for the initial setup of the set of exemplar accounts have to be explored. This could identify the distinctive characteristics of the secondary market that are not currently well represented in the proposed methodology. Finally, alternate approaches for user expertise and influence measurement should be considered to investigate their performance on exhibition success measurement.

\bibliographystyle{spbasic}
\bibliography{artists-as-brands-bib}

\begin{thebibliography}{65}
\providecommand{\natexlab}[1]{#1}
\providecommand{\url}[1]{{#1}}
\providecommand{\urlprefix}{URL }
\expandafter\ifx\csname urlstyle\endcsname\relax
  \providecommand{\doi}[1]{DOI~\discretionary{}{}{}#1}\else
  \providecommand{\doi}{DOI~\discretionary{}{}{}\begingroup
  \urlstyle{rm}\Url}\fi
\providecommand{\eprint}[2][]{\url{#2}}

\bibitem[{Abbing(2002)}]{poor-artists}
Abbing H (2002) Why Are Artists Poor? The Exceptional Economy of the Arts.
  Amsterdam University Press

\bibitem[{{\relax AMMA \& artprice.com}(2016)}]{rama2016}
{\relax AMMA \& artpricecom} (2016) The art market in 2015. Available from:
  http://imgpublic.artprice.com/pdf/rama2016\_en.pdf, [1 November 2016]

\bibitem[{And{\' e}hn et~al(2014)And{\' e}hn, Kazeminia, Lucarelli, and
  Sevin}]{Andehn2014}
And{\' e}hn M, Kazeminia A, Lucarelli A, Sevin E (2014) User-generated place
  brand equity on twitter: The dynamics of brand associations in social media.
  Place Branding and Public Diplomacy 10(2):132--144, \doi{10.1057/pb.2014.8},
  \urlprefix\url{http://dx.doi.org/10.1057/pb.2014.8}

\bibitem[{Arias et~al(2014)Arias, Arratia, and
  Xuriguera}]{Arias:2014:FTD:2542182.2542190}
Arias M, Arratia A, Xuriguera R (2014) Forecasting with twitter data. ACM Trans
  Intell Syst Technol 5(1):8:1--8:24, \doi{10.1145/2542182.2542190},
  \urlprefix\url{http://doi.acm.org/10.1145/2542182.2542190}

\bibitem[{Artfacts(2016{\natexlab{a}})}]{artfacts-stella}
Artfacts (2016{\natexlab{a}}) Artfacts analysis page for frank stella
  accessible without a subscription. Available from:
  http://www.artfacts.net/index.php/pageType/career\_analyser/artist/23/
  lang/1, [31 October 2016]

\bibitem[{Artfacts(2016{\natexlab{b}})}]{artfacts-top100}
Artfacts (2016{\natexlab{b}}) Artfacts artist ranking - top 100. Available
  from: http://www.artfacts.net/en/ artists/ top100.html, [31 October 2016]

\bibitem[{Artfacts(2016{\natexlab{c}})}]{artfacts}
Artfacts (2016{\natexlab{c}}) Artfacts homepage. Available from:
  http://www.artfacts.net/, [31 October 2016]

\bibitem[{{\relax artnet}(2016)}]{artnet}
{\relax artnet} (2016) Artnet homepage. Available from: http://www.artnet.com,
  [31 October 2016]

\bibitem[{{\relax artnet news}(2015)}]{artnet100-2015}
{\relax artnet news} (2015) 100 most influential people in the art world.
  Available from
  https://news.artnet.com/art-world/100-art-world-influencers-part-one-373718,
  https://news.artnet.com/art-world/100-most-influential-art-people-part-two-374075,
  https://news.artnet.com/art-world/most-influential-art-people-part-three-374084,
  [6 November 2016]

\bibitem[{{\relax artnet news}(2016)}]{artnet100-2016}
{\relax artnet news} (2016) 100 most influential people in the art world.
  Available from
  https://news.artnet.com/art-world/artnet-titans-2016-part-one-654851,
  https://news.artnet.com/art-world/artnet-titans-2016-part-two-654854,
  https://news.artnet.com/art-world/artnet-titans-2016-part-three-654857, [6
  November 2016]

\bibitem[{ArtNexus(2016)}]{artnexus}
ArtNexus (2016) Artnexus auction results. Available from:
  http://artnexus.com/Auctions.aspx, [3 November 2016]

\bibitem[{artprice(2016)}]{artprice}
artprice (2016) artprice homepage. Available from: http://www.artprice.com, [31
  October 2016]

\bibitem[{ArtReview(2015)}]{power100-2015}
ArtReview (2015) 2015 power 100. Available from
  https://artreview.com/power\_100/2015/, [6 November 2016]

\bibitem[{ArtReview(2016)}]{power100-2016}
ArtReview (2016) 2016 power 100. Available from
  https://artreview.com/power\_100/, [6 November 2016]

\bibitem[{Artsy(2015)}]{artsy-cities}
Artsy (2015) Artsy editorial: The 15 most influential art world cities of 2015.
  Available from
  https://www.artsy.net/article/artsy-editorial-contemporary-art-s-most-influential-cities,
  [6 November 2016]

\bibitem[{Becker(1982)}]{art-worlds-becker}
Becker HS (1982) Art Worlds. University of California Press

\bibitem[{Bier(2016)}]{artsy-cur-EU}
Bier A (2016) Artsy editorial: The 20 most influential young curators in
  europe. Available from
  https://www.artsy.net/article/artsy-editorial-the-20-most-influential-young-curators-in-europe,
  [6 November 2016]

\bibitem[{Blei et~al(2003)Blei, Ng, and Jordan}]{blei2003latent}
Blei DM, Ng AY, Jordan MI (2003) Latent dirichlet allocation. Journal of
  machine Learning research 3(Jan):993--1022

\bibitem[{BlouinArtinfo(2016)}]{blouin}
BlouinArtinfo (2016) Blouin art sales index. Available from:
  http://artsalesindex.artinfo.com/, [3 November 2016]

\bibitem[{Boll(2011)}]{boll-forsale}
Boll D (2011) Art for sale. Hatje Cantz

\bibitem[{Bollen et~al(2011)Bollen, Mao, and Zeng}]{Bollen20111}
Bollen J, Mao H, Zeng X (2011) Twitter mood predicts the stock market. Journal
  of Computational Science 2(1):1 -- 8,
  \doi{http://dx.doi.org/10.1016/j.jocs.2010.12.007}

\bibitem[{Cha et~al(2010)Cha, Haddadi, Benevenuto, and
  Gummadi}]{Cha10measuringuser}
Cha M, Haddadi H, Benevenuto F, Gummadi KP (2010) Measuring user influence in
  twitter: The million follower fallacy. In: in ICWSM ’10: Proceedings of
  international AAAI Conference on Weblogs and Social

\bibitem[{Cheng et~al(2014)Cheng, Yan, Lan, and Guo}]{6778764}
Cheng X, Yan X, Lan Y, Guo J (2014) Btm: Topic modeling over short texts. IEEE
  Transactions on Knowledge and Data Engineering 26(12):2928--2941,
  \doi{10.1109/TKDE.2014.2313872}

\bibitem[{Chung(2015)}]{chung2015}
Chung AD (2015) Brand personality research on twitter. Master thesis, The
  University of Texas at Austin

\bibitem[{@CSLCHSnMore(2016)}]{picasso-surgeon}
@CSLCHSnMore (2016) {\relax\emph{``Never go to a plastic surgeon with pictures
  of Picasso on his office wall.''}, Twitter, 29 Jun 2016 10:57AM}. Available
  from https://twitter.com/CSLCHSnMore/status/748213928207884289, [5 November
  2016]

\bibitem[{Culotta and Cutler(2016)}]{doi:10.1287/mksc.2015.0968}
Culotta A, Cutler J (2016) Mining brand perceptions from twitter social
  networks. Marketing Science 35(3):343--362

\bibitem[{Danto(1964)}]{danto-artworld}
Danto A (1964) The artworld. The Journal of Philosophy 61(19):571--584,
  \urlprefix\url{http://www.jstor.org/stable/2022937}

\bibitem[{FindArtInfo(2016)}]{FindArtInfo}
FindArtInfo (2016) Findartinfo homepage. Available from:
  http://www.findartinfo.com, [3 November 2016]

\bibitem[{Gayo-Avello(2013)}]{GayoAvello20131250}
Gayo-Avello D (2013) Nepotistic relationships in twitter and their impact on
  rank prestige algorithms. Information Processing \& Management 49(6):1250 --
  1280, \doi{http://dx.doi.org/10.1016/j.ipm.2013.06.003}

\bibitem[{Gotthardt(2016)}]{artsy-cur-US}
Gotthardt A (2016) Artsy editorial: The 20 most influential young curators in
  the united states. Available from
  https://www.artsy.net/article/artsy-editorial-the-20-most-influential-young-curators-in-the-united-states,
  [6 November 2016]

\bibitem[{Grampp(1989)}]{pricing-priceless}
Grampp WD (1989) Pricing the Priceless: Art, Artists and Economics. Basic Books

\bibitem[{Graw(2010)}]{graw-highprice}
Graw I (2010) High Price: Art between the Market and Cebrity Culture. Sternberg
  Press

\bibitem[{He et~al(2013)He, Zha, and Li}]{He2013464}
He W, Zha S, Li L (2013) Social media competitive analysis and text mining: A
  case study in the pizza industry. International Journal of Information
  Management 33(3):464 -- 472,
  \doi{http://dx.doi.org/10.1016/j.ijinfomgt.2013.01.001}

\bibitem[{Hofmann(1999)}]{Hofmann:1999:PLS:312624.312649}
Hofmann T (1999) Probabilistic latent semantic indexing. In: Proceedings of the
  22Nd Annual International ACM SIGIR Conference on Research and Development in
  Information Retrieval, ACM, New York, NY, USA, SIGIR '99, pp 50--57,
  \doi{10.1145/312624.312649}

\bibitem[{Hong and Davison(2010)}]{Hong:2010:EST:1964858.1964870}
Hong L, Davison BD (2010) Empirical study of topic modeling in twitter. In:
  Proceedings of the First Workshop on Social Media Analytics, ACM, New York,
  NY, USA, SOMA '10, pp 80--88, \doi{10.1145/1964858.1964870}

\bibitem[{@jeremylafty(2015)}]{jeremylafty}
@jeremylafty (2015) {\relax\emph{``bruh i swear i just seen vincent van gogh
  on the train''}, Twitter, 30 Apr 2015 10:31AM}. Available from
  https://twitter.com/jeremylafty/status/593830064162148353, [5 November 2016]

\bibitem[{Jin et~al(2010)Jin, Gallagher, Cao, Luo, and
  Han}]{Jin:2010:WSM:1873951.1874196}
Jin X, Gallagher A, Cao L, Luo J, Han J (2010) The wisdom of social multimedia:
  Using flickr for prediction and forecast. In: Proceedings of the 18th ACM
  International Conference on Multimedia, ACM, New York, NY, USA, MM '10, pp
  1235--1244, \doi{10.1145/1873951.1874196}

\bibitem[{Kinsella(2016)}]{tefaf2016}
Kinsella E (2016) What does tefaf 2016 art market report tell us about the
  global art trade? Available from:
  https://news.artnet.com/market/tefaf-2016-art-market-report-443615, [3
  November 2016]

\bibitem[{Leavitt et~al(2009)Leavitt, Burchard, Fisher, and Gilbert}]{leavitt}
Leavitt A, Burchard E, Fisher D, Gilbert S (2009) The influentials: New
  approaches for analyzing influence on twitter, technical report, web ecology
  project. url: http://www.webecologyproject.org/2009/09/
  analyzing-influence-on-twitter/

\bibitem[{Liu et~al(2015)Liu, Wu, Li, and Li}]{Liu20153893}
Liu L, Wu J, Li P, Li Q (2015) A social-media-based approach to predicting
  stock comovement. Expert Systems with Applications 42(8):3893 -- 3901,
  \doi{http://dx.doi.org/10.1016/j.eswa.2014.12.049}

\bibitem[{Liu et~al(2014)Liu, Kliman-Silver, and Mislove}]{ICWSM148043}
Liu Y, Kliman-Silver C, Mislove A (2014) The tweets they are a-changin’:
  Evolution of twitter users and behavior. In: International AAAI Conference on
  Web and Social Media

\bibitem[{Luo et~al(2013)Luo, Zhang, and Duan}]{Luo2013}
Luo X, Zhang J, Duan W (2013) Social media and firm equity value. Information
  Systems Research 24(1):146--163, \doi{10.1287/isre.1120.0462}

\bibitem[{{\relax Natasha Degen (ed.)}(2013)}]{degen-market}
{\relax Natasha Degen (ed)} (2013) The Market, Whitechapel Documents of
  Contemporary Art. The MIT Press

\bibitem[{Oliveira et~al(2013)Oliveira, Cortez, and Areal}]{Oliveira2013}
Oliveira N, Cortez P, Areal N (2013) On the predictability of stock market
  behavior using stocktwits sentiment and posting volume. In: Correia L, Reis
  LP, Cascalho J (eds) Progress in Artificial Intelligence: 16th Portuguese
  Conference on Artificial Intelligence, EPIA 2013, Angra do Hero{\' i}smo,
  Azores, Portugal, September 9-12, 2013. Proceedings, Springer Berlin
  Heidelberg, Berlin, Heidelberg, pp 355--365

\bibitem[{Peetz(2015)}]{peetz2015}
Peetz MH (2015) Time-aware online reputation analysis. Phd thesis, University
  of Amsterdam

\bibitem[{{\relax Periferic Biennial}(2008)}]{artfacts-interview}
{\relax Periferic Biennial} (2008) {\relax Interview with Marek Claassen, the
  director of artfacts.net by Zsuzsa Laszlo}. Available from:
  https://perifericbiennial.wordpress.com/2008/10/20/interview-with-with-marek-claassen-the-director-of-artfactsnet/,
  [3 November 2016]

\bibitem[{Rehurek and Sojka(2010)}]{Rehurek10softwareframework}
Rehurek R, Sojka P (2010) Software framework for topic modelling with large
  corpora. In: In Proceedings of the LREC 2010 Workshop on New Challenges for
  NLP Frameworks, pp 45--50

\bibitem[{Roesslein(2016)}]{tweepy}
Roesslein J (2016) Tweepy version 3.5.0. Available from http://www.tweepy.org/,
  [5 November 2016]

\bibitem[{Smailovi{\' c} et~al(2013)Smailovi{\' c}, Gr{\v c}ar, Lavra{\v c},
  and {\v Z}nidar{\v s}i{\v c}}]{Smailovic2013}
Smailovi{\' c} J, Gr{\v c}ar M, Lavra{\v c} N, {\v Z}nidar{\v s}i{\v c} M
  (2013) Predictive sentiment analysis of tweets: A stock market application.
  In: Holzinger A, Pasi G (eds) Human-Computer Interaction and Knowledge
  Discovery in Complex, Unstructured, Big Data: Third International Workshop,
  HCI-KDD 2013, Held at SouthCHI 2013, Maribor, Slovenia, July 1-3, 2013.
  Proceedings, Springer Berlin Heidelberg, Berlin, Heidelberg, pp 77--88

\bibitem[{Statista(2016)}]{statista-social-users}
Statista (2016) Most famous social network sites worldwide as of september
  2016, ranked by number of active users (in millions). Available from:
  https://www.statista.com/statistics/272014/global-social-networks-ranked-by-number-of-users/,
  [3 November 2016]

\bibitem[{Thompson(2010)}]{12-million}
Thompson D (2010) The \$12 Million Stuffed Shark: The Curious Economics of
  Contemporary Art. St. Martin's Griffin

\bibitem[{Thornton(2008)}]{seven-days-art-world}
Thornton S (2008) Seven Days in the Art World. W. W. Norton \& Company

\bibitem[{Tucker(2015)}]{Tucker15quantifyingproduct}
Tucker CS (2015) Quantifying product favorability and extracting notable
  product features using large scale social media data. In: Journal of
  Computing and Information Science in Engineering

\bibitem[{{\relax Twitter Inc.}(2016{\natexlab{a}})}]{twitter-rate-limits}
{\relax Twitter Inc} (2016{\natexlab{a}}) Api rate limits. Available from
  https://dev.twitter.com/rest/public/rate-limiting, [5 November 2016]

\bibitem[{{\relax Twitter Inc.}(2016{\natexlab{b}})}]{twitter-firehose}
{\relax Twitter Inc} (2016{\natexlab{b}}) Get statuses/firehose. Available from
  https://dev.twitter.com/streaming/reference/get/statuses/firehose, [5
  November 2016]

\bibitem[{{\relax Twitter Inc.}(2016{\natexlab{c}})}]{twitter-streaming-api}
{\relax Twitter Inc} (2016{\natexlab{c}}) Get statuses/sample. Available from
  https://dev.twitter.com/rest/public/search, [5 November 2016]

\bibitem[{{\relax Twitter Inc.}(2016{\natexlab{d}})}]{twitter-search-api}
{\relax Twitter Inc} (2016{\natexlab{d}}) The search api. Available from
  https://dev.twitter.com/rest/public/search, [5 November 2016]

\bibitem[{{\relax Twitter Inc.}(2016{\natexlab{e}})}]{twitter-tweets}
{\relax Twitter Inc} (2016{\natexlab{e}}) Tweets. Available from
  https://dev.twitter.com/overview/api/tweets, [5 November 2016]

\bibitem[{{\relax Twitter Inc.}(2016{\natexlab{f}})}]{twitter-pagination}
{\relax Twitter Inc} (2016{\natexlab{f}}) Working with timelines. Available
  from https://dev.twitter.com/rest/public/timelines, [5 November 2016]

\bibitem[{Velthuis(2007)}]{Talking-Prices}
Velthuis O (2007) Talking Prices: Symbolic Meanings of Prices on the Market for
  Contemporary Art, fourth printing edn. Princeton University Press

\bibitem[{Weng et~al(2010)Weng, Lim, Jiang, and
  He}]{Weng:2010:TFT:1718487.1718520}
Weng J, Lim EP, Jiang J, He Q (2010) Twitterrank: Finding topic-sensitive
  influential twitterers. In: Proceedings of the Third ACM International
  Conference on Web Search and Data Mining, ACM, New York, NY, USA, WSDM '10,
  pp 261--270, \doi{10.1145/1718487.1718520}

\bibitem[{Wikipedia(2016)}]{wikipedia}
Wikipedia (2016) English wikipedia dump on 01/10/2016. Available from
  https://dumps.wikimedia.org/enwiki/20161001/, [1 October 2016]

\bibitem[{Yang et~al(2012)Yang, Yang, Jiang, and
  Zhang}]{Yang:2012:SMM:2389707.2389714}
Yang CC, Yang H, Jiang L, Zhang M (2012) Social media mining for drug safety
  signal detection. In: Proceedings of the 2012 International Workshop on Smart
  Health and Wellbeing, ACM, New York, NY, USA, SHB '12, pp 33--40,
  \doi{10.1145/2389707.2389714}

\bibitem[{Yu et~al(2013)Yu, Duan, and Cao}]{Yu2013919}
Yu Y, Duan W, Cao Q (2013) The impact of social and conventional media on firm
  equity value: A sentiment analysis approach. Decision Support Systems
  55(4):919 -- 926, \doi{http://dx.doi.org/10.1016/j.dss.2012.12.028}, 1.
  Social Media Research and Applications 2. Theory and Applications of Social
  Networks

\bibitem[{Zhao et~al(2011)Zhao, Jiang, Weng, He, Lim, Yan, and
  Li}]{Zhao:2011:CTT:1996889.1996934}
Zhao WX, Jiang J, Weng J, He J, Lim EP, Yan H, Li X (2011) Comparing twitter
  and traditional media using topic models. In: Proceedings of the 33rd
  European Conference on Advances in Information Retrieval, Springer-Verlag,
  Berlin, Heidelberg, ECIR'11, pp 338--349

\end{thebibliography}

\end{document}